\documentclass[a4paper,UKenglish,cleveref, autoref, thm-restate]{lipics-v2021}

\pdfoutput=1 
\hideLIPIcs  

\usepackage{mathtools}
\usepackage{stmaryrd}
\usepackage{xspace}
\usepackage{tikz}
\usetikzlibrary{arrows.meta,positioning,calc,decorations.pathreplacing,shapes.geometric,backgrounds,fit}
\definecolor{apxBlue}{HTML}{0072B2}
\definecolor{apxVerm}{HTML}{D55E00}
\definecolor{apxGreen}{HTML}{009E73}
\definecolor{apxOrange}{HTML}{E69F00}
\definecolor{apxPurple}{HTML}{8E5AA8}
\definecolor{apxSky}{HTML}{56B4E9}
\definecolor{apxGray}{HTML}{6B6B6B}

\tikzset{
  apx/arr/.style={-{Stealth[length=2mm]},semithick},
  apx/lat/.style={{Stealth[length=1.5mm]}-{Stealth[length=1.5mm]},thin,apxGray},
  apx/axis/.style={-{Stealth[length=1.6mm]},apxGray},
  apx/tick/.style={font=\scriptsize,text=apxGray},
  apx/loc/.style={draw,rounded corners=2pt,align=center,inner sep=2.5pt,
    minimum width=9mm,minimum height=6mm,font=\small,line width=0.6pt},
  apx/base/.style={apx/loc,draw=apxGreen},
  apx/flow/.style={apx/loc,draw=apxBlue},
  apx/silent/.style={apx/arr,apxGreen},
  apx/lab/.style={font=\scriptsize,align=center,inner sep=1pt},
  apx/state/.style={circle,draw,line width=0.6pt,minimum size=8mm,inner sep=0pt,font=\small},
  apx/accept/.style={apx/state,double,double distance=1.2pt},
  apx/box/.style={draw,rounded corners=3pt,align=center,inner sep=3pt,
    font=\small,line width=0.6pt,inner xsep=6pt,inner ysep=4pt},
  apx/brace/.style={decorate,decoration={brace,amplitude=4pt,raise=2pt},apxGray},
  apx/evA/.style={circle,fill=apxBlue,inner sep=0pt,minimum size=4.2pt},
  apx/evD/.style={rectangle,fill=apxVerm,inner sep=0pt,minimum size=4.2pt},
}

\makeatletter
\AtBeginDocument{\@fleqnfalse}
\makeatother

\newcommand{\TPTL}{\ensuremath{\mathsf{TPTL}}\xspace}
\newcommand{\MTL}{\ensuremath{\mathsf{MTL}}\xspace}
\newcommand{\STL}{\ensuremath{\mathsf{STL}}\xspace}
\newcommand{\LHA}{\ensuremath{\mathsf{LHA}}\xspace}
\newcommand{\TA}{\ensuremath{\mathsf{TA}}\xspace}
\newcommand{\SWA}{\ensuremath{\mathsf{SWA}}\xspace}
\newcommand{\HA}{\ensuremath{\mathsf{HA}}\xspace}

\title{On the Inexpressibility of Maximum Latency in TPTL and LHA} 

\author{Ankit Pradhan}{University of Texas at Austin, United States \and \url{https://ankpradh.github.io/} }{ankpradh@utexas.edu}{https://orcid.org/0000-0003-4700-8344}{}

\author{Kenneth L. McMillan}{University of Texas at Austin, United States \and \url{https://mcmil.net/}}{kenmcmil@gmail.com}{https://orcid.org/0009-0000-9380-1939}{}

\authorrunning{A. Pradhan and K. L. McMillan} 

\Copyright{Ankit Pradhan and Kenneth L. McMillan} 



\category{} 

\relatedversion{} 

\funding{This work was supported by the National Science Foundation under Grant No. 2422130.}

\nolinenumbers 

\EventEditors{John Q. Open and Joan R. Access}
\EventNoEds{2}
\EventLongTitle{42nd Conference on Very Important Topics (CVIT 2016)}
\EventShortTitle{CVIT 2016}
\EventAcronym{CVIT}
\EventYear{2016}
\EventDate{December 24--27, 2016}
\EventLocation{Little Whinging, United Kingdom}
\EventLogo{}
\SeriesVolume{42}
\ArticleNo{1}

\begin{document}

\maketitle

\begin{abstract}
Maximum latency is the property that every packet entering a queue departs within
a fixed time bound of its arrival. Although this is a basic performance requirement,
expressing it for queues of unrestricted size requires more than a bound on the
time between events. We prove that maximum latency cannot be expressed in future
Timed Propositional Temporal Logic (\TPTL) with rational clock constants under
continuous-time semantics and in nondeterministic Linear Hybrid Automata (\LHA)
with bounded rate intervals, affine assignments, and invariants given by arbitrary
Boolean combinations of linear comparisons. These results also extend
to future Metric Temporal Logic (\MTL) by translation into \TPTL, and to Timed
and Stopwatch Automata by inclusion in \LHA. We also prove inexpressibility in
Signal Temporal Logic (\STL) over cumulative arrival and departure counts.
Such limitations motivate richer logics for performance specifications.
\end{abstract}

\section{Introduction}

In networked systems, a common performance property is maximum latency that
relates arrival and departure of packets in a queue under a fixed delay bound.
Such bounds arise in router buffers, host transmission queues, and message
queues between services. We can use arrival and departure events to describe delay
independently of the queue implementation, provided each arrival is matched
to its corresponding departure.
In other words, if packets depart in arrival order, the requirement is that
the $i$-th departure occur no later than a fixed duration $\Delta$ after the
$i$-th arrival. One can, in general, impose no restrictions on the number of packets
that may be pending (so the backlog can be unbounded), and thus the property requires
correspondence by event order as well as a comparison of event times.

Delay bounds are central to the analysis of communication networks.
For instance, Network calculus studies worst-case packet-delay guarantees through cumulative
arrival and departure functions~\cite{NetworkCalculus} for integrated-service networks~\cite{ParekhGallager1994} and
real-time multimedia channels~\cite{FerrariVerma1990} and related timing requirements
arise in deadline-aware datacenter transport~\cite{VamananHasanVijaykumar2012},
on-chip communication~\cite{ShiBurns2008}, and real-time
scheduling~\cite{JosephPandya1986}. In this paper, we ask whether a fixed
delay bound can be specified from the individual arrival and departure events in established timed
logics and automata. We are interested in this problem since addressing expressibility
concerns can help in choosing a language for performance specifications. 

Timed temporal logics can specify the response property for a rational
delay bound $\Delta$, namely that every arrival is followed by some departure within
$\Delta$ time units.
It is easy to see that maximum latency implies the response property, but not
conversely, since the response property does not match departures to arrivals,
and one departure may witness several arrivals. For example, let $\Delta=1$, with
arrivals at $0$ and $1/4$ and departures at $1/2$ and $2$. The response property
is satisfied since the departure at $1/2$ can serve both arrivals, yet the waiting
time of the second packet is $7/4 > \Delta$.

That the response property fails to express maximum latency does not settle
expressibility in Metric Temporal Logic (\MTL), Signal Temporal Logic (\STL) or
Timed Propositional Temporal Logic (\TPTL), since another formula might
specify maximum latency.
This question can also be extended to automata models such as Timed Automata (\TA),
Stopwatch Automata (\SWA), and Linear Hybrid Automata (\LHA).
Hybrid Automata (\HA) with non-linear dynamics are more
expressive~\cite{HA1993}, but they are also harder to analyze. We
hypothesized that simpler timed logics and automata suffice to express
maximum latency as a specification that can be combined with other properties.
It turns out that this is not the case.

\subsection{Contributions}

We establish three non-expressibility results for maximum latency in
continuous time, with no restrictions imposed on the number of pending packets.
These proofs use counterexamples with strictly increasing real timestamps,
so the separations also hold when simultaneous events are allowed.

\begin{enumerate}
\item Future \TPTL~\cite{TPTL1994Alur} with rational clock constants
cannot express maximum latency under continuous-time semantics. 
Our countermodels are infinite periodic traces (as the specifications also range over infinite traces),
and the result holds for strict and non-strict until, with no fixed bound on the number
of freeze variables. Since future \MTL~\cite{MTL1993} with rational constants
translates into future \TPTL, the result also holds for \MTL.

\item Nondeterministic \LHA~\cite{HA1993,Henzinger1996} with bounded rate
intervals, affine assignments, and invariants given by arbitrary Boolean
combinations of linear comparisons cannot express maximum latency for any
positive latency bound.
The result holds over finite timed words and permits silent transitions
and unobservable delays. Consequently, the separation extends to \TA and
the Cassez--Larsen stopwatch model~\cite{SWA2000} by inclusion in \LHA.

\item Boolean \STL~\cite{STL2004} over cumulative arrival and departure
counts cannot express maximum latency for any positive latency bound. We allow
arbitrary atomic predicates on arrival and departure counts, and intervals
with arbitrary real endpoints.
\end{enumerate}

\subsection{Related work}

\subsubsection*{Networking.}
Delay bounds and deadlines have been studied extensively in networking
and real-time systems~\cite{NetworkCalculus,ParekhGallager1994,FerrariVerma1990,VamananHasanVijaykumar2012,ShiBurns2008,JosephPandya1986}.
Verifying such performance requirements using a timed logic or automaton
is dependent on whether the formalism can express the property exactly.

\subsubsection*{Timed and hybrid automata.}
Timed automata were introduced in the seminal work of Alur and
Dill~\cite{TA1994Alur} and generalized to hybrid automata in the work of
Alur et al.~\cite{HA1993}, with the theory further developed by
Henzinger~\cite{Henzinger1996}. Alur and Dill~\cite{TA1994Alur} also show
that no timed automaton accepts the timed language in which no two events
are exactly one time unit apart, since this requires remembering unboundedly
many timestamps. Maximum latency poses a similar difficulty. In subsequent work
on timed-language expressiveness, Boja\'nczyk and Lasota~\cite{BojanczykLasota2012}
give a timed Myhill--Nerode characterization of deterministic timed languages,
while Cassez and Larsen~\cite{SWA2000} show that stopwatches with silent
transitions and unobservable delays have the timed-language expressiveness
of their linear hybrid automata. We retain Cassez and Larsen's observation
semantics and prove maximum-latency separation for a \LHA class generalizing
their model, so the separation also applies to their stopwatch extension
and timed automata. Note that for the latter, there is another route via
untiming, since the untimed language of maximum latency, the Dyck words
over arrivals and departures, is not regular. This argument does not extend
to these stopwatch automata or \LHA, whose untimed languages
need not be regular, since \LHA can count with assignments $x:=x\pm1$.

\subsubsection*{Timed temporal logics.}
Alur and Henzinger develop \TPTL with the freeze
quantifier~\cite{TPTL1994Alur} and study the complexity and expressiveness
of real-time temporal logics~\cite{MTL1993}.
Bouyer, Chevalier, and Markey~\cite{TPTLExpr2010} prove that \TPTL is
strictly more expressive than \MTL under both pointwise and continuous
semantics. We study the expressive limitation of \TPTL itself through
maximum latency, so the resulting separation also applies to \MTL.
Maler and Nickovic~\cite{STL2004} introduce \STL for real-valued signals
with atomic predicates that map the current signal value to a Boolean value,
such as a threshold test $s(t)>c$, and bounded metric temporal operators.

\subsubsection*{Ehrenfeucht--Fra\"iss\'e games.}
The Ehrenfeucht--Fra\"iss\'e (EF) method originates in work on partial
isomorphisms by Fra\"iss\'e~\cite{Fraisse1956} and games for
first-order theories by Ehrenfeucht~\cite{Ehrenfeucht1961}. Later, Pandya and
Shah~\cite{PandyaShah2011} develop \MTL EF games over finite timed words
to compare timed logics and their fragments, while Carapelle et
al.~\cite{CarapelleEtAl2014} define games for \MTL and \TPTL over
infinite data words.
We use this method for continuous-time \TPTL to prove that, for each
candidate formula, Duplicator wins a required number of rounds on two
traces, only one of which satisfies maximum latency.

\subsubsection*{Organization.}
We define queue traces and maximum latency in Section~\ref{sec:queue-preliminaries}
while explaining the proof strategies in Section~\ref{sec:proof-strategy}.
In Sections~\ref{sec:tptl-ef-separation}, \ref{sec:stl-separation},
and \ref{sec:strict-swa-lha-separation}, we provide detailed proofs of inexpressibility
for \TPTL, \STL, and \LHA respectively and conclude in Section~\ref{sec:conclusion}.

\section{Queues, Traces and Maximum Latency}
\label{sec:queue-preliminaries}

Consider a simple unbounded first-in-first-out (FIFO) queue. We are interested
in two kinds of events occuring in the queue: (1) the arrival of a unit or packet
of data, and (2) its departure.
To model performance behaviors of a queue, we first need the time of occurence
of these events w.r.t. a common origin. Time is interpreted
on nonnegative reals.

\begin{definition}[Queue trace]
\label{def:queue-trace}
A queue trace is a finite or infinite sequence of timestamped events
$w=(t_j,e_j)_j$, indexed from $0$, with time $t_j\in\mathbb R_{\geq0}$
and label $e_j\in\{A,D\}$ and for all ${j \in \mathbb N_0=\{0,1,2,\ldots\}}$, $t_j \leq t_{j+1}$ (non-decreasing).
A trace is locally finite, meaning that every bounded real-time
interval contains only finitely many event occurrences.
\end{definition}

Nondecreasing timestamps allow simultaneous events, while strictly
increasing timestamps satisfy $t_j<t_{j+1}$ for all $j \in \mathbb N_0$.
\begin{figure}[t]
  \centering
  \begin{tikzpicture}[x=0.9cm,y=1cm,font=\small]
  \draw[->,black!40] (0,0) -- (8,0) node[right,text=black] {$\infty$};
  \foreach \t in {0.2,0.4,...,7.6}
    \draw[black!25] (\t,0) -- (\t,-0.06);
  \foreach \t in {0,1,...,7}{
    \draw[black!40] (\t,0.08) -- (\t,-0.1);
    \node[below,font=\scriptsize,text=black!40] at (\t,-0.1) {$\t$};
  }
  \foreach \t in {0.3,1.7,2.4,4.15,5.8,7.2}{
    \draw[densely dotted,black!50] (\t,-0.16) -- (\t,-0.48);
    \draw[thick] (\t,-0.16) -- (\t,0.16);
    \node[below] at (\t,-0.48) {$\t$};
  }
  \node at (0.3,0.35) {$A$};
  \foreach \height in {0.35,0.65,0.95}
    \node at (1.7,\height) {$A$};
  \node at (2.4,0.35) {$D$};
  \node at (4.15,0.35) {$D$};
  \node at (4.15,0.65) {$D$};
  \node at (4.15,0.95) {$A$};
  \node at (5.8,0.35) {$D$};
  \node at (7.2,0.35) {$D$};
\end{tikzpicture}
  \caption{A queue trace with simultaneous arrivals and departures.}
  \label{fig:queue-trace}
\end{figure}
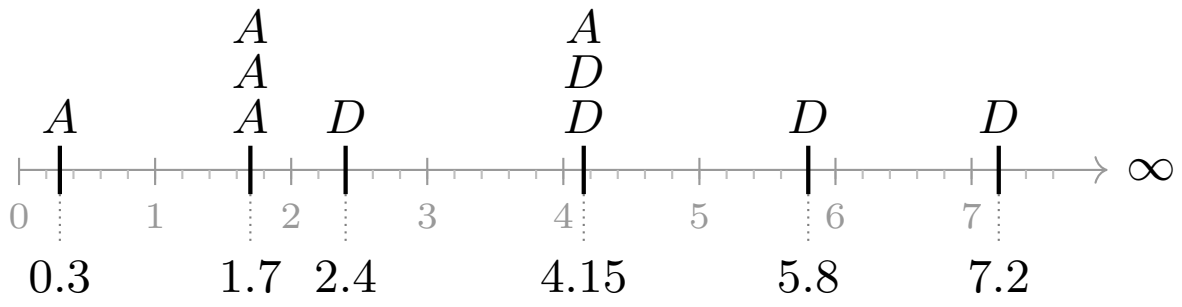
Figure~\ref{fig:queue-trace} depicts one such queue trace with three arrivals
occurring at time $1.7$, while two departures and one arrival occur at time $4.15$.
To record how many arrivals and departures have occurred by a real time $t\geq0$,
we use cumulative counts $a(t)$ and $d(t)$, respectively, including every
occurrence at or before time $t$:
\[
 \begin{aligned}
 a(t)=\#\{j\mid e_j=A,\ t_j\leq t\} &\qquad&
 d(t)=\#\{j\mid e_j=D,\ t_j\leq t\}
 \end{aligned}
\]
Local finiteness assumption implies that $a(t)$ and $d(t)$ are finite at every finite
time, and for a finite trace, can remain constant once all events have occurred.

\begin{definition}[Valid trace]
\label{def:valid-trace}
A trace is valid if, for all $t\geq0$, $d(t)\leq a(t)$.
\end{definition}
Let $a_i$ and $d_i$ denote the timestamp of occurence of the $(i+1)^{\mathrm{th}}$
arrival or departure event where $i\geq0$. Here departure event $i$ is interpreted
as the departure of the arrival event $i$.

\begin{definition}[Maximum latency]
\label{def:maxlat}
For $\Delta>0$, a valid queue trace $w$ satisfies maximum latency with bound $\Delta$, if
\begin{equation}
 \label{eq:maxlat}
 w\models\mathrm{maxlat}(a,d,\Delta)\;\triangleq\;\forall t\geq0.\;a(t)\leq d(t+\Delta)
\end{equation}
\end{definition}

\begin{lemma}[Count and timestamp equivalence]
\label{lem:maxlat-count-timestamps}
For $\Delta>0$, a valid queue trace satisfies
$\mathrm{maxlat}(a,d,\Delta)$ if and only if every arrival $i$ has
a corresponding departure $i$ with $d_i\leq a_i+\Delta$.
\end{lemma}

\begin{proof}
Since timestamps are nondecreasing, $a(t)\geq i+1$ if and only if $a_i\leq t$, and similarly for $d(t)$.
[$\Rightarrow$] For arrival $i$, $a(a_i)\geq i+1$,
so $d(a_i+\Delta)\geq i+1$ by assumption, hence departure $i$ exists and
$d_i\leq a_i+\Delta$.
[$\Leftarrow$] Fix $t\geq0$ with $a(t)\geq1$ and let $i=a(t)-1$. Then $a_i\leq t$, so
$d_i\leq a_i+\Delta\leq t+\Delta$, i.e., $d(t+\Delta)\geq
i+1=a(t)$. If $a(t)=0$, the inequality is immediate.
\end{proof}

Note that a finite valid trace with an unmatched arrival does not satisfy the
property. The definition permits $a_i=d_i$, so zero latency is allowed. For the trace
in Figure~\ref{fig:queue-trace}, the largest difference $d_i-a_i$ is $5.8-1.7=4.1$,
and hence satisfies maximum latency when $\Delta\geq4.1$.

A temporal formula expresses $\mathrm{maxlat}(a,d,\Delta)$ if, at time
$0$, the formula holds on exactly the valid queue traces satisfying the property,
while an automaton does the same if it accepts exactly the satisfying traces among
the valid queue traces.

\section{Proof Strategy}
\label{sec:proof-strategy}

To prove inexpressibility in a logical formalism or automata model, it is often
sufficient to find two models that differ on the property but cannot be
distinguished by a proposed formula or automaton.
In this section, we briefly describe the strategies used to prove the
inexpressibility of maximum latency in timed logics such as \TPTL, \MTL, and \STL
and automata models such as \LHA, \TA, and \SWA.

\subsection{Independent arrivals and departures}

Since maximum latency relates each arrival to its corresponding departure across
arbitrarily many events, we construct traces where arrivals and departures
depend on independently chosen parameters.
We employ three such constructions:
\begin{itemize}
  \item \emph{Periodic queuing pattern}:
  We use periodic traces in which each period contains a block of arrivals
  followed by a block of departures. We choose a common period length set
  to at most the latency bound and separate parameters for the arrival and
  departure counts. This ensures maximum latency when the counts agree, while
  packet delays are unbounded when there are more arrivals than departures per period.

  \item \emph{All arrivals before departures}:
  We use finite traces with a fixed number of arrivals followed by the same
  number of departures, and choose separate vectors of real parameters for the
  arrival and departure times. If the vectors are equal, each departure is at the
  deadline of its corresponding arrival. If they differ, at least one departure is late.

  \item \emph{Arrival and departure bursts}:
  We use finite traces with two bursts of arrivals followed by two bursts of
  departures, and vary how the arrivals are divided between the arrival bursts.
  Packets of the first arrival burst that do not leave in the first departure burst
  need to wait for the second and thus miss the latency bound.
\end{itemize}

All our constructions employ strictly increasing timestamps since a specification
which is correct on all valid traces with nondecreasing timestamps must therefore
be correct on these traces as well.

\subsection{Preserving satisfaction and acceptance}
A correct specification must accept every trace that satisfies maximum latency
and reject every trace that violates it. For any candidate \TPTL or \STL formula
or \LHA automaton, we find one trace of each kind that it cannot distinguish.
That is, the formula has the same truth value on both traces or the automaton
accepts both traces.
\begin{itemize}
  \item \emph{Matching times}:
  For \TPTL or \STL, we employ an Ehrenfeucht--Fra\"iss\'e (EF)
  game~\cite{Fraisse1956,Ehrenfeucht1961} to compare a trace satisfying maximum latency
  with one violating it. We choose the traces for a fixed candidate formula
  so that Duplicator can preserve labels, order, and clock comparisons
  throughout the rounds required by the formula's operator nesting. By induction on
  the formula, Duplicator's victory gives the same truth value on both
  traces, implying that the proposed formula cannot express maximum latency.

  \item \emph{Joining accepting runs}:
  We split accepting \LHA runs between arrivals and departures, using the
  prefix-and-suffix argument from nondeterministic finite-automaton lower
  bounds~\cite{GlaisterShallit1996}. If two such runs for different parameter
  vectors reach the same automaton configuration after the last arrival
  (location, variable values, and observed time),
  the arrival prefix of one can be followed by the departure continuation of
  the other, producing an accepted trace that violates maximum latency.
  So in a correct automaton, accepting runs for different parameter vectors
  never reach the same configuration after the last arrival.
\end{itemize}

\subsection{Bounds from a finite description}

We exploit the finite description of formulas or automata to find two parameter
choices whose traces differ on maximum latency but that the formula or automaton
cannot distinguish. This works because our constructions offer more parameter
choices than a finite description can separate.
\begin{itemize}
  \item For \TPTL or \STL, we vary the number of arrivals per period or in the first arrival burst. The operator nesting
  of the formula bounds the number of game rounds, and for a fixed number of rounds
  the arrival blocks fall into finitely many classes in which Duplicator can match
  every move~\cite{Riba2012}. Since there are infinitely many arrival counts, the
  pigeonhole principle gives two different counts in the same class. We then choose
  the period length so that Duplicator's moves also preserve the clock comparisons
  of the formula.

  \item For \LHA, we use more timing parameters than there are real values in a
  configuration after the last arrival, namely the variable values and the observed
  time~\cite{LuoTsitsiklis1993}. Within each class of runs, this configuration
  depends affinely on the parameters. If different parameter vectors always reached
  different configurations, the parameters covered by each class would lie in a
  lower-dimensional affine subspace. Runs fall into countably many such
  classes~\cite{Zaslavsky1975}, and by the Baire category theorem these subspaces
  cannot cover all parameter vectors.
\end{itemize}

\subsection{Translations and scaling}

To keep the core arguments simple, we prove them on a restricted class and
use translations or scaling to extend them to the general case. These translations
preserve formula truth and accepted timed languages, so a formula or automaton
expressing maximum latency still expresses it after translation.
We then pick the counterexamples based on the translated formula or automaton.

\section{Timed Propositional Temporal Logic}
\label{sec:tptl-ef-separation}

\subsection{Syntax and continuous-time semantics}
\label{sec:tptl-semantics}

We use future \TPTL~\cite{TPTL1994Alur,TPTLExpr2005} with rational
clock constants and continuous-time semantics.
Let $\mathsf{AP}$ be a finite set of atomic propositions and
$\mathsf{Clk}$ a set of clock variables. A formula $\varphi$ has the syntax
\[
\begin{aligned}
 \varphi::={}&p\mid\neg\varphi\mid\varphi\wedge\varphi
       \mid\varphi\mathbf U\varphi\mid x\bowtie c\mid x.\varphi
\end{aligned}
\]
where $p\in\mathsf{AP}$, $x\in\mathsf{Clk}$, $c\in\mathbb Q$, and
$\bowtie\,\in\{<,\leq,=,\neq,\geq,>\}$.
Intuitively, $x.\varphi$ freezes clock $x$ at the current time,
$x\bowtie c$ compares the time elapsed from that freeze to the current
time with $c$, and $\alpha\mathbf U\beta$ states that $\beta$
holds at some later time and $\alpha$ holds until then.
We use $\vee$, $\top$ and $\bot$ as the usual abbreviations.

Next, we interpret these formulas over timed state sequences
$(\sigma_i,I_i)_{i\geq0}$~\cite{TPTLExpr2005}, where the monotonic,
pairwise disjoint intervals $I_i$ cover $\mathbb R_{\geq0}$ and
$\sigma_i\subseteq\mathsf{AP}$ gives propositions that hold on interval
$I_i$. Equivalently, we can represent such a sequence by a signal
$w:\mathbb R_{\geq0}\to2^{\mathsf{AP}}$ defined by $w(t)=\sigma_i$
for $t\in I_i$. Singleton intervals are permitted, so a proposition may
hold at an isolated event time.

We require finite variability, meaning that every bounded time interval
splits into finitely many intervals on which $w$ is constant.
A clock valuation $\nu$ assigns to each clock the time at which it was last frozen.
We write $w,\nu,t\models\varphi$ when formula $\varphi$ holds on signal $w$
at time $t$ under valuation $\nu$. An atomic proposition $p$ holds when
$p\in w(t)$, and Boolean connectives have their usual semantics.
Clock comparisons, freeze binders and until are interpreted by
\[
\begin{aligned}
 w,\nu,t\models x\bowtie c
 &\quad\Longleftrightarrow\quad t-\nu(x)\bowtie c\\
 w,\nu,t\models x.\varphi
 &\quad\Longleftrightarrow\quad
 w,\nu[x\mapsto t],t\models\varphi\\
 w,\nu,t\models\alpha\mathbf U\beta
 &\quad\Longleftrightarrow\quad
 \exists u\geq t\ \bigl(w,\nu,u\models\beta
 \wedge\forall v\in[t,u)\;
   w,\nu,v\models\alpha\bigr).
\end{aligned}
\]
Note that this interpretation of until is non-strict. The main proof uses strict
until, which instead requires $u>t$ and $\alpha$ holding only on $(t,u)$. This also covers
the strict until version of Bouyer et al.~\cite{TPTLExpr2005}, which requires $\alpha\vee\beta$
rather than $\alpha$ on $(t,u)$, since it can be written as $(\alpha\vee\beta)\mathbf U\beta$
in our version. We extend the proof to non-strict until afterwards.
Finally, we evaluate specifications at time $0$ with $\nu(x)=0$ for every clock.

For maximum latency, let $\mathsf{AP}=\{A,D\}$ and represent a queue
trace by the signal $w$ for which $A\in w(t)$ when an arrival occurs at $t$,
and $D\in w(t)$ when a departure occurs at $t$. At every other time,
$w(t)=\varnothing$. If the event times $0<e_0<e_1<\cdots$ are locally finite, $w$ is the
signal of the timed state sequence with intervals
$[0,e_0),\{e_0\},(e_0,e_1),\{e_1\},\ldots$. This encoding is useful because we can leverage countermodels
with distinct event times without concerning ourselves with multiplicity of
arrival and departure events, since if maximum latency is not expressible with
distinct event times, it cannot be expressed when multiplicity is allowed.

\subsection{EF game and formula preservation}
\label{sec:tptl-ef-game}

One way to show indistinguishability of structures is via Ehrenfeucht--Fra\"iss\'e (EF)
games~\cite{Ehrenfeucht1961,Fraisse1956}, which characterize when two structures satisfy the same first-order sentences.
The game is played for a fixed number of rounds by two players, Spoiler and
Duplicator. In each round, Spoiler selects an element of one structure and
Duplicator responds in the other. Spoiler tries to expose a difference between
the structures, while Duplicator tries to preserve a partial isomorphism between
the selected elements, and if Duplicator succeeds in every round, the structures
cannot be distinguished by sentences with that many nested quantifiers.

To show that \TPTL cannot express maximum latency, we play such a game on two
traces, one satisfying and one violating the property, and show that Duplicator
wins. To this end, Duplicator
must match each selected time, possibly one at which no event occurs, so that
the matched times agree on propositions, order, and comparisons of their
differences with the clock constants of the formula. Every round adds a
new pair of matched times and keeps the earlier pairs, since a \TPTL clock frozen at
one selected time may be compared at a later selected time. If Duplicator wins, the formula has the same truth
value on both traces. For a \TPTL formula $\varphi$, we record the clock
comparisons that the game must preserve in the finite set
\[
  E_\varphi=\bigl\{(\bowtie,c):x\bowtie c\text{ occurs in }\varphi
                    \text{ for some clock }x\bigr\}
\]
and we measure the required number of rounds by a rank function defined
recursively on the syntax of the formula:
\[
\begin{aligned}
  \operatorname{rk}(p)&=\operatorname{rk}(x\bowtie c)=0,
  \quad&\quad\operatorname{rk}(\alpha\wedge\beta)
    &=\max\{\operatorname{rk}(\alpha),\operatorname{rk}(\beta)\},\\
  \operatorname{rk}(\neg\alpha)
    &=\operatorname{rk}(x.\alpha)=\operatorname{rk}(\alpha),
    \quad&\quad\operatorname{rk}(\alpha\mathbf U\beta)
    &=\max\{\operatorname{rk}(\beta)+1, \operatorname{rk}(\alpha)+2\}.
\end{aligned}
\]
Atoms and clock constraints require no new round, and a freeze formula records
the current time without selecting another. For $\alpha\mathbf U\beta$, one
round selects a later time at which $\beta$ holds, and if the condition on
$\alpha$ is challenged, a second round can select an intermediate time.

\begin{definition}[Game position]
\label{def:tptl-game-position}
Let $K,L:\mathbb R_{\geq0}\to2^{\mathsf{AP}}$ be two signals, and let
$H$ be a finite index set. A game position between $K$ and $L$ is a family
\[
  P=\bigl((t_i,t'_i)\bigr)_{i\in H}
\]
where $t_i,t'_i\in\mathbb R_{\geq0}$ are chosen in $K$ and $L$, respectively.
For $u,u'\in\mathbb R_{\geq0}$, let $P\oplus(u,u')$ denote the position
obtained by adjoining $(u,u')$ to $P$ with a fresh index. Every pair indexed by
$H$ remains in the extended position.
\end{definition}

Let $\operatorname{PartIso}_{E_\varphi}(P)$ hold if and only if the position
$P$ satisfies the following partial isomorphism conditions for every $i,j\in H$:
\begin{align}
  K(t_i)&\quad=\quad L(t'_i)
  \tag*{(\textsc{label})}
  \label{eq:tptl-ef-label}\\
  t_i<t_j&\quad\Longleftrightarrow\quad t'_i<t'_j
  \tag*{(\textsc{order})}
  \label{eq:tptl-ef-order}\\
  t_i-t_j\bowtie c&\quad\Longleftrightarrow\quad
  t'_i-t'_j\bowtie c
  \qquad \text{for } (\bowtie,c)\in E_\varphi
  \tag*{(\textsc{metric})}
  \label{eq:tptl-ef-metric}
\end{align}
Condition~(\textsc{label}) requires equal event labels at matched times,
Condition~(\textsc{order}) requires the selected times to have the same order
in both traces and Condition~(\textsc{metric}) requires agreement on every clock
comparison occurring in $\varphi$.

\begin{definition}[Winning relation]
\label{def:tptl-winning-relation}
Let $G_r(P)$ mean that Duplicator wins from position $P$ with $r$ rounds
remaining. It can be defined recursively by
\begin{align}
  G_0(P)&\quad\Longleftrightarrow\quad
  \operatorname{PartIso}_{E_\varphi}(P)
  \tag*{(\textsc{base})}\\
  G_{r+1}(P)&\quad\Longleftrightarrow\quad
  \operatorname{PartIso}_{E_\varphi}(P)
  \tag*{(\textsc{step})}\\
  &\quad\phantom{\Longleftrightarrow}\quad
    \wedge\bigl(\forall u\in\mathbb R_{\geq0}\,
       \exists u'\in\mathbb R_{\geq0}.\,
       G_r(P\oplus(u,u'))\bigr)\notag\\
  &\quad\phantom{\Longleftrightarrow}\quad
    \wedge\bigl(\forall u'\in\mathbb R_{\geq0}\,
       \exists u\in\mathbb R_{\geq0}.\,
       G_r(P\oplus(u,u'))\bigr)\notag
\end{align}
where the second conjunct of (\textsc{step}) covers Spoiler's moves in $K$
and Duplicator's answers in $L$, and the third the reverse.
\end{definition}

The game begins at position $P_0$ with the single matched pair $(t_0,t'_0)=(0,0)$.
The two rounds for until mirror the until moves of Pandya and Shah~\cite{PandyaShah2011}
and Carapelle et al.~\cite{CarapelleEtAl2014}. Unlike their games, which keep only
the latest pair and, for \TPTL, register values, ours keeps all pairs, so the
preservation proof below can track freezes by a map
$h:\mathsf{Clk}\to H$ giving the pair at which each clock was last frozen,
together with the current index $i\in H$ of the pair at which a
subformula is evaluated. The map $h$ determines the clock valuations
\[
  \nu_h(x)=t_{h(x)}
  \qquad
  \nu'_h(x)=t'_{h(x)},
\]
so the elapsed values of $x$ at the pair $(t_i,t'_i)$ are $t_i-\nu_h(x)$ and
$t'_i-\nu'_h(x)$. Initially, $i=0$ and $h(x)=0$ for every clock $x$.
A freeze $x.\alpha$ sets $h(x)$ to $i$, and for $\alpha\mathbf U\beta$, the
proof evaluates $\beta$ and $\alpha$ at the pairs selected for the witness and
the intermediate time, with $h$ unchanged. We need only the direction from
winning strategies to formula agreement.

\begin{lemma}[Preservation for continuous \TPTL]
\label{lem:tptl-ef-preservation}
Let $P$ be a position with $G_q(P)$ for some $q\geq0$. Then for every
\TPTL formula $\theta$ with $\operatorname{rk}(\theta)\leq q$ and
$E_\theta\subseteq E_\varphi$,
every index $i\in H$, and every map $h:\mathsf{Clk}\to H$,
\[
  K,\nu_h,t_i\models\theta
  \quad\Longleftrightarrow\quad
  L,\nu'_h,t'_i\models\theta.
\]
\end{lemma}

\begin{proof}
We use induction on $\theta$, simultaneously for all $q$ and $P$.
Condition~(\textsc{label}) proves the
atomic case and Condition~(\textsc{metric}), applied to $i$ and $h(x)$,
proves the case $x\bowtie c$. Negation and conjunction follow from the
induction hypotheses. For $x.\alpha$, assign the current index $i$ to $x$
on both sides and apply the induction hypothesis to $\alpha$.

For the until case, suppose that $u>t_i$ witnesses $\alpha\mathbf U\beta$ in $K$.
When Spoiler selects $u$, the second conjunct of (\textsc{step}) gives a response
$u'$ in $L$ with $G_{q-1}(P\oplus(u,u'))$, where $(u,u')$ has a fresh index $k$.
Condition~(\textsc{order}) gives $u'>t'_i$, and since $q-1\geq\operatorname{rk}(\beta)$,
the induction hypothesis with current index $k$ and the same map $h$ shows that
$\beta$ holds at $u'$.

To show that $\alpha$ holds throughout $(t'_i,u')$, let Spoiler select an arbitrary
$v'$ in this interval. The third conjunct of (\textsc{step}) gives a response $v$
in $K$ with $G_{q-2}(P\oplus(u,u')\oplus(v,v'))$. This position
still contains $(t_i,t'_i)$ and $(u,u')$, so Condition~(\textsc{order}) gives
$t_i<v<u$, and the witness assumption ensures $K,\nu_h,v\models\alpha$. Since
$q-2\geq\operatorname{rk}(\alpha)$, the induction hypothesis with the index of
$(v,v')$ as the current index gives $L,\nu'_h,v'\models\alpha$. Interchanging $K$
and $L$ proves the converse. The selections of $u$ and $v$ account for the two
rank increments in $\operatorname{rk}(\alpha\mathbf U\beta)$.
\end{proof}

We obtain Duplicator's strategies from a simpler game on labeled linear
orders. A labeled linear order over an alphabet $\Sigma$ is a linearly
ordered set $M$ whose points carry labels in $\Sigma$, which may be infinite.
An interval $I$ with labels $t\mapsto w(t)$ is one example, with $\Sigma=2^{\mathsf{AP}}$.

The \emph{labeled-order game} on orders $M$ and $M'$ starts from tuples
$\bar y=(y_1,\ldots,y_\ell)$ and $\bar y'=(y'_1,\ldots,y'_\ell)$ of matched
points. In each round, Spoiler selects any point in either order, and Duplicator
answers with a point in the other, extending both tuples.
Duplicator wins $q$ further rounds if, initially and after each
round, matched points have equal labels and the two tuples have the same order
and equality relations, and we write $\mathcal O_q(M,\bar y;M',\bar y')$ when
it has such a winning strategy. This game thus keeps Conditions~(\textsc{label})
and~(\textsc{order}) of Definition~\ref{def:tptl-winning-relation} but drops
Condition~(\textsc{metric}), which we recover afterwards.

\begin{lemma}[Finite signatures]
\label{lem:finite-order-game-types}
For a finite alphabet $\Sigma$ and integers $q,\ell\geq0$, labeled linear
orders over $\Sigma$ with $\ell$ selected points admit a finite classification
such that $\mathcal O_q(M,\bar y;M',\bar y')$ holds whenever $(M,\bar y)$ and
$(M',\bar y')$ are in the same class.
\end{lemma}

\begin{proof}
We classify a labeled order $M$ with $\ell$ selected points
$\bar y=(y_1,\ldots,y_\ell)$ by a signature $\operatorname{sig}_{q,\ell}(M,\bar y)$,
defined by recursion on the number $q$ of remaining rounds. Signatures are a
game-based form of the $q$-round types of Ehrenfeucht--Fra\"iss\'e
theory~\cite{Libkin2004,Riba2012}, and we apply the standard argument that, for
fixed $q$ and $\ell$, there are finitely many signatures and equal signatures let
Duplicator win. For $q=0$, the signature records the label
of each $y_i$ and whether $y_i<y_j$, $y_i=y_j$, or $y_j<y_i$ for every pair $i,j$.
There are finitely many such records because $\Sigma$ and $\ell$ are finite.
For $q+1$, it adds the signatures of all one-point extensions,
\begin{align*}
\operatorname{sig}_{q+1,\ell}(M,\bar y)
  &=\bigl(\operatorname{sig}_{0,\ell}(M,\bar y),\operatorname{Ext}_{q,\ell}(M,\bar y)\bigr)\\
\operatorname{Ext}_{q,\ell}(M,\bar y)
  &=\{\operatorname{sig}_{q,\ell+1}(M,\bar y\cdot u):u\in M\}
\end{align*}
where $\bar y\cdot u$ appends $u$ to $\bar y$. By induction on $q$,
$\operatorname{sig}_{q,\ell}$ takes finitely many values for every $\ell$. This
holds for $q=0$, and if $\operatorname{sig}_{q,\ell+1}$ takes finitely many values,
then $\operatorname{Ext}_{q,\ell}$ is one of finitely many subsets of them.

Now let $M,M'$ have selected tuples $\bar y,\bar y'$ of length $\ell$ with equal
signatures. We show by induction on $q$ that Duplicator can match $q$ further
rounds. For $q=0$, the selected points already agree on labels, equality, and
order. For $q+1$, suppose that Spoiler selects $u$ in $M$. Since
$\operatorname{Ext}_{q,\ell}(M,\bar y)=\operatorname{Ext}_{q,\ell}(M',\bar y')$,
some $u'$ in $M'$ satisfies
\[
 \operatorname{sig}_{q,\ell+1}(M,\bar y\cdot u)
 =\operatorname{sig}_{q,\ell+1}(M',\bar y'\cdot u')
\]
and by the induction hypothesis Duplicator can match the remaining $q$ rounds from
$\bar y\cdot u$ and $\bar y'\cdot u'$. Selections in $M'$ are handled symmetrically.
\end{proof}

On a representation note, we write $\operatorname{sig}_{q,0}(M)$ for
$\operatorname{sig}_{q,0}(M,())$ when no points are selected initially, omitting
the empty tuple.

To recover Condition~(\textsc{metric}), we choose a common time unit $T>0$
such that all clock constants are integer multiples of $T$, and divide time
into periods $[nT,(n+1)T)$ for $n\in\mathbb N_0$. Each time $t$ has period
number $n=\lfloor t/T\rfloor$ and \emph{phase} $\xi_t=t/T-n\in[0,1)$, so that
$t=(n+\xi_t)T$. Our strategy keeps period numbers unchanged and preserves the
order and equality of all selected phases, including those from different
periods. This preserves clock comparisons, since for $t=(n+\xi_t)T$ and
$u=(m+\xi_u)T$, comparing $t-u$ with a clock constant $c=kT$ for some integer $k$
depends only on $n-m-k$ and, when $n-m-k=0$, on the order of $\xi_t$ and $\xi_u$.

For a signal $w$, let $M_w^T$ be the labeled linear order on $[0,1)$ with the
usual order and labeling $x\longmapsto\bigl(w((n+x)T)\bigr)_{n\in\mathbb N_0}$,
so phases with equal labels in $M_K^T$ and $M_L^T$ carry the same propositions
in every period. These labels lie in the infinite alphabet
$(2^{\mathsf{AP}})^{\mathbb N_0}$, but if $w$ is $T$-periodic, each label is a
constant sequence, which we identify with its value in $2^{\mathsf{AP}}$.
A \emph{phase strategy} for $q$ rounds is a winning strategy in the
labeled-order game on $M_K^T$ and $M_L^T$ starting from phase $0$ selected
on both sides, as in $\mathcal O_q(M_K^T,(0);M_L^T,(0))$. The next lemma lifts this strategy to
the timed game of Definition~\ref{def:tptl-winning-relation}.

\begin{lemma}[Phase strategies]
\label{lem:tptl-phase-strategy}
Given $T>0$, signals $K,L$, an integer $q\geq0$ and a formula $\varphi$ such
that every $(\bowtie,c)\in E_\varphi$ has $c=kT$ for some $k\in\mathbb N_0$,
if $\mathcal O_q(M_K^T,(0);M_L^T,(0))$ holds, then $G_q(P_0)$ holds in the
game of Definition~\ref{def:tptl-winning-relation} between $K$ and $L$.
\end{lemma}

\begin{proof}
We extend the phase strategy from phases to the complete signals $K$ and $L$.
When Spoiler plays on $K$ at time $t=(n+\xi_t)T$, the phase strategy answers
$\xi_t$ with some phase $x'$, and Duplicator chooses $t'=(n+x')T$ in $L$, which has
the same period number $n$ and phase $\xi_{t'}=x'$. Moves in $L$ are answered
symmetrically. Duplicator maintains a single instance of the phase strategy over
all selected phases, including phases taken from different periods. Matched
phases have equal labels, that is, equal sequences, and their entries at the
common period number $n$ give $K(t)=L(t')$, which is Condition~(\textsc{label}).
Selected times compare first by period number and then by phase. Since each
response keeps the period number and the phase strategy preserves the order and
equality of phases, two selected times in $K$ are ordered or equal if and only
if their matches in $L$ are, giving Condition~(\textsc{order}).

For Condition~(\textsc{metric}), consider selected times $t,u$ in $K$
with matches $t',u'$ in $L$:
\[
\begin{aligned}
  t&=(n+\xi_t)T, \quad &u&=(m+\xi_u)T,\\
  t'&=(n+\xi_{t'})T, \quad &u'&=(m+\xi_{u'})T.
\end{aligned}
\]
Given a clock constant $c=kT$ with $k\in\mathbb N_0$,
\[
  t-u=(n-m+\xi_t-\xi_u)T
  \qquad
  t'-u'=(n-m+\xi_{t'}-\xi_{u'})T
\]
where both phase differences lie in $(-1,1)$. Hence, if $n-m<k$, both time
differences are less than $kT$, and if $n-m>k$, both exceed $kT$, so in either
case they agree on every comparison with $kT$. If $n-m=k$, then
$t-u\bowtie kT$ if and only if $\xi_t\bowtie\xi_u$, and $t'-u'\bowtie kT$ if and
only if $\xi_{t'}\bowtie\xi_{u'}$. The phase strategy preserves the order and equality of $\xi_t$ and $\xi_u$,
so $t-u\bowtie c$ holds if and only if $t'-u'\bowtie c$ for every
$(\bowtie,c)\in E_\varphi$. Finally, the initial pair $(0,0)$ corresponds to the
phase $0$ selected in both orders, so $G_q(P_0)$ holds.
\end{proof}

\subsection{Periodic traces}
\label{sec:tptl-periodic-traces}

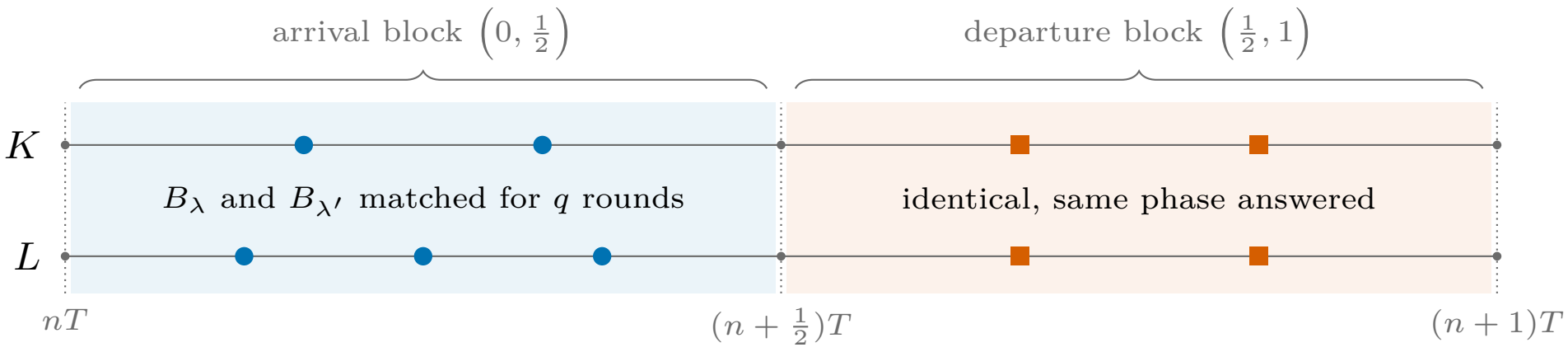
\begin{figure}[t]
\centering
\begin{tikzpicture}[x=11.5cm,y=0.85cm,font=\small]
  \fill[apxBlue!8] (0.004,-0.35) rectangle (0.496,1.45);
  \fill[apxVerm!8] (0.504,-0.35) rectangle (0.996,1.45);
  \foreach \x in {0,0.5,1}
    \draw[apxGray,densely dotted] (\x,-0.35) -- (\x,1.45);
  \draw[apx/brace] (0.01,1.5) -- node[above=5pt,font=\scriptsize] {arrival block $\left(0,\frac12\right)$} (0.49,1.5);
  \draw[apx/brace] (0.51,1.5) -- node[above=5pt,font=\scriptsize] {departure block $\left(\frac12,1\right)$} (0.99,1.5);
  \foreach \y/\name/\na in {1.05/K/2,0/L/3}{
    \draw[apxGray] (0,\y) -- (1,\y);
    \node[left=2pt] at (0,\y) {$\name$};
    \foreach \x in {0,0.5,1} \fill[apxGray] (\x,\y) circle (1pt);
    \foreach \i in {1,...,\na}
      \node[apx/evA] at ({\i/(2*(\na+1))},\y) {};
    \foreach \j in {1,2}
      \node[apx/evD] at ({0.5+\j/6},\y) {};
  }
  \node[font=\scriptsize,align=center,fill=apxBlue!8,inner sep=1pt] at (0.25,0.52)
    {$B_\lambda$ and $B_{\lambda'}$ matched for $q$ rounds};
  \node[font=\scriptsize,align=center,fill=apxVerm!8,inner sep=1pt] at (0.75,0.52)
    {identical, same phase answered};
  \foreach \x/\l in {0/{nT},0.5/{(n+\frac12)T},1/{(n+1)T}}
    \node[below,apx/tick] at (\x,-0.35) {$\l$};
\end{tikzpicture}
\caption{One period of the countermodels $K=W^T_{\lambda,\lambda}$ and
$L=W^T_{\lambda',\lambda}$ of Lemma~\ref{lem:tptl-periodic-ef-pair}, drawn
for $\lambda=2$ and $\lambda'=3$, with event times from
Equations~\eqref{eq:tptl-arrival-times} and~\eqref{eq:tptl-departure-times}. The
phase strategy answers each phase in the same part of the period, namely the
boundary $\{0\}$, the arrival block, the midpoint $\left\{\frac12\right\}$ or the
departure block (dotted lines and shaded bands). It uses the $q$-round match
of the arrival blocks $B_\lambda$ and $B_{\lambda'}$ and the identity
elsewhere. We represent arrival events with blue circles and departure events with vermilion squares.}
\label{fig:app-tptl-periods}
\end{figure}

Let $\lambda$ and $\mu$ be positive integers, and define $W_{\lambda,\mu}^{T}$ by
repeating in every period $n\in\mathbb N_0$:
\begin{align}
  A_{n,i}&=T\left(n+\frac{i+1}{2(\lambda+1)}\right)
       &&0\leq i<\lambda
  \label{eq:tptl-arrival-times}\\
  D_{n,j}&=T\left(n+\frac12+\frac{j+1}{2(\mu+1)}\right)
       &&0\leq j<\mu
  \label{eq:tptl-departure-times}
\end{align}
where $A_{n,i}$ and $D_{n,j}$ are labeled $A$ and $D$, respectively,
and all other times are unlabeled. This ensures that each period contains
an arrival block in its first half and a departure block in its second half
with distinct timestamps for all events, as Figure~\ref{fig:app-tptl-periods} shows.

\begin{lemma}[Validity of the periodic queues]
\label{lem:tptl-periodic-validity}
If $\mu\leq\lambda$, then $W_{\lambda,\mu}^{T}$ represents a valid queue trace with locally
finite, distinct event times, in which every packet departs.
\end{lemma}

\begin{proof}
Counting from $0$, the $k^{th}$ arrival occurs in period
$\lfloor k/\lambda\rfloor$ and the $k^{th}$ departure in period
$\lfloor k/\mu\rfloor\geq\lfloor k/\lambda\rfloor$, as $\mu\leq\lambda$. Since
arrivals precede departures within a period and each period has $\mu\geq1$
departures, the $k^{th}$ arrival precedes the $k^{th}$ departure for every $k$, and
since a bounded interval meets finitely many periods, event times are locally finite.
\end{proof}

\begin{lemma}[Indistinguishable periodic traces]
\label{lem:tptl-periodic-ef-pair}
For every real $\Delta>0$, if the clock constants in $\varphi$ are
nonnegative, there are integers $0<\lambda<\lambda'$ and a real $T\in(0,\Delta]$
such that $G_{\operatorname{rk}(\varphi)}(P_0)$ holds in the game between
$K=W_{\lambda,\lambda}^{T}$ and $L=W_{\lambda',\lambda}^{T}$.
\end{lemma}

\begin{proof}
Let $q=\operatorname{rk}(\varphi)$. Since the set of rational constants in
$E_\varphi$ is finite, we can choose
a positive common multiple $N$ of their denominators with $N\geq1/\Delta$. Set $T=1/N$, so $0<T\leq\Delta$.
Every $(\bowtie,c)\in E_\varphi$ then has $c=kT$ with $k\in\mathbb N_0$,
since the denominator of $c$ divides $N$ and $c\geq0$.

For each positive integer $\lambda$, let $B_\lambda$ be the labeled linear
order on the open phase interval $\left(0,\tfrac12\right)$ with label $\{A\}$ at
$\frac{i+1}{2(\lambda+1)}$ for $0\leq i<\lambda$ and label $\varnothing$
elsewhere. This is the first half-period of $W^T_{\lambda,\mu}$ rescaled
by $t\mapsto t/T$, for any $\mu$. By Lemma~\ref{lem:finite-order-game-types},
there are finitely many values of $\operatorname{sig}_{q,0}(B_\lambda)$.
Therefore, by the infinite pigeonhole principle, we have positive integers
$\lambda<\lambda'$ with equal signatures, and hence
$\mathcal O_q(B_\lambda,();B_{\lambda'},())$.
No points are selected initially in these open blocks, which exclude phase $0$.

Set $K=W^T_{\lambda,\lambda}$ and $L=W^T_{\lambda',\lambda}$.
Since $K$ and $L$ are $T$-periodic, $M_K^T$ and $M_L^T$ are labeled in
$2^{\mathsf{AP}}$.
We split $M_K^T$ and $M_L^T$ into four parts: the initial boundary $\{0\}$, the
arrival block $\left(0,\tfrac12\right)$, the midpoint $\left\{\tfrac12\right\}$ and
the departure block $\left(\tfrac12,1\right)$. Duplicator builds a phase strategy for $q$ rounds by answering
each phase with a phase in the same part. The arrival blocks of $M_K^T$ and $M_L^T$
are copies of $B_\lambda$ and $B_{\lambda'}$, so Duplicator uses the $q$-round
match between them obtained above. On the other parts, $K$ and $L$ agree because both
have $\lambda$ departures per period, so Duplicator answers with the same phase.
The match on each part preserves labels and order within that part. Order
between parts is also preserved, since every answer lies in the same part as
the move. Lemma~\ref{lem:tptl-phase-strategy} then gives $G_q(P_0)$.
\end{proof}

\subsection{Maximum-latency separation}

\begin{theorem}[Continuous-time \TPTL EF theorem]
\label{thm:maxlat-tptl-ef-separation}
For every real $\Delta>0$, no future \TPTL formula with rational clock
constants and strict until expresses $\mathrm{maxlat}(a,d,\Delta)$ over
continuous-time traces, even on locally finite traces with strictly
increasing event times.
\end{theorem}

\begin{proof}
Suppose that formula $\varphi$ expresses maximum latency with bound $\Delta$. Future
temporal operators never evaluate a clock constraint $x\bowtie c$ at a time $t$
earlier than $\nu(x)$, so $t-\nu(x)\geq0$ and every constraint with $c<0$ has
a fixed truth value.

Construct $\widehat{\varphi}$ by replacing each constraint having $c<0$ by
$\top$ if $\bowtie$ is $>$, $\geq$ or $\neq$, and by $\bot$ otherwise. It is easy to use induction on
$\varphi$ to show that $\widehat{\varphi}$ and $\varphi$ hold on exactly the same
traces and have the same rank. Thus we can eliminate negative clock constants
from $\varphi$.

Now, we apply Lemma~\ref{lem:tptl-periodic-ef-pair} to $\widehat{\varphi}$
with bound $\Delta$, obtaining $\lambda,\lambda',T$ and the traces $K=W_{\lambda,\lambda}^{T}$
and $L=W_{\lambda',\lambda}^{T}$. $K$ and $L$ are valid queue traces in which every packet
departs, by Lemma~\ref{lem:tptl-periodic-validity}.
Taking $P=P_0$, $i=0$ and $h(x)=0$ for every clock $x$ in
Lemma~\ref{lem:tptl-ef-preservation} makes $\nu_h=\nu'_h=\nu_0$, the
initial valuation with $\nu_0(x)=0$, so
$K,\nu_0,0\models\widehat{\varphi}$ if and only if
$L,\nu_0,0\models\widehat{\varphi}$.

In $K$, every arrival and its corresponding departure occur in the same
period, less than $T\leq\Delta$ apart, so $K$ satisfies
maximum latency by Lemma~\ref{lem:maxlat-count-timestamps}.
Since $\widehat{\varphi}$ is assumed to express maximum
latency with bound $\Delta$, we have $K,\nu_0,0\models\widehat{\varphi}$.

In $L$, counting from $0$, the $k^{th}$ arrival occurs in period
$\lfloor k/\lambda'\rfloor$ and the $k^{th}$ departure in period
$\lfloor k/\lambda\rfloor$, as in the proof of
Lemma~\ref{lem:tptl-periodic-validity}. Choose an integer $m>\Delta/T+1$
and let $k=\lambda\lambda'm$. The $k^{th}$ departure occurs after time
$\frac{k}{\lambda}T=\lambda'mT$, whereas the $k^{th}$ arrival occurs before
$\left(\frac{k}{\lambda'}+1\right)T=(\lambda m+1)T$. Therefore, the $k^{th}$
departure follows the $k^{th}$ arrival by more than
$\bigl((\lambda'-\lambda)m-1\bigr)T>\Delta$, so $L$ violates maximum latency and
$L,\nu_0,0\not\models\widehat{\varphi}$, which contradicts the equivalence above.
\end{proof}

\begin{corollary}[Non-strict continuous until]
\label{cor:maxlat-tptl-nonstrict-separation}
Theorem~\ref{thm:maxlat-tptl-ef-separation} also holds for non-strict until.
\end{corollary}

\begin{proof}
Let $\mathbf U_s$ and $\mathbf U_n$ denote strict and non-strict until.
Define a translation $\mathcal N$ that preserves atomic formulas, Boolean
connectives, and freeze binders, with
\[
\begin{aligned}
 \mathcal N(\alpha\mathbf U_n\beta)
 ={}&\mathcal N(\beta)
 \vee\bigl(\mathcal N(\alpha)\wedge
       (\mathcal N(\alpha)\mathbf U_s\mathcal N(\beta))\bigr).
\end{aligned}
\]
At an evaluation time $t$, a non-strict witness $u$ either equals $t$, where
$\beta$ holds, or exceeds $t$, in which case $\alpha$ holds at $t$ and
$\alpha\mathbf U_s\beta$ holds at $t$ with the same witness.
Induction on formulas then shows that $\mathcal N$ preserves truth at
every time under every clock valuation. Consequently, a non-strict
formula expressing maximum latency would translate into a strict formula
expressing the same property, contradicting
Theorem~\ref{thm:maxlat-tptl-ef-separation}.
\end{proof}

\subsection{Consequence for Metric Temporal Logic}

It is well known that every future \MTL formula~\cite{MTL1996,MTL1993} has an equivalent \TPTL
formula over the same continuous-time traces~\cite{TPTLExpr2005,TPTLExpr2010}.
The two logics differ in how until bounds delays. In \MTL, $\varphi\mathbf U_I\psi$
at the current time $t$ requires the delay $u-t$ of its witness $u$ to lie in $I$.
\TPTL has no interval on until, but freezing a fresh clock $x$ at $t$ lets a
comparison at $u$ impose the same restriction. We can thus define a recursive
translation $\mathcal T$ from \MTL to \TPTL that leaves atomic propositions
unchanged, commutes with Boolean connectives, and sets
\[
  \mathcal T(\varphi\mathbf U_I\psi)
  =x.\bigl(\mathcal T(\varphi)\mathbf U
       (\mathcal T(\psi)\wedge (x\in I))\bigr)
\]
where $x\in I$ is an abbreviation for a conjunction of clock comparisons expressing
that the elapsed time belongs to interval $I$~\cite{TPTLExpr2010}. We can use the
same translation for both strict and non-strict until.

\begin{corollary}[\MTL separation]
\label{cor:maxlat-mtl-separation}
For every real $\Delta>0$, no \MTL formula with rational interval endpoints
expresses $\mathrm{maxlat}(a,d,\Delta)$ over continuous-time traces,
under either the strict or the non-strict until semantics.
\end{corollary}

\begin{proof}
The translation produces a future \TPTL formula whose clock constants
are the interval endpoints in \MTL. Thus, an \MTL formula expressing maximum
latency would yield a \TPTL formula expressing the same property,
contrary to Theorem~\ref{thm:maxlat-tptl-ef-separation}
and Corollary~\ref{cor:maxlat-tptl-nonstrict-separation}.
\end{proof}

\section{Signal Temporal Logic}
\label{sec:stl-separation}

We now consider \STL~\cite{STL2004}, which extends \MTL with atomic
predicates over real-valued signals. For a queue trace $w$, let
$\sigma_w(t)=(a(t),d(t))$ for $t\geq0$, where $a$ and $d$ are the
cumulative arrival and departure counts of $w$ defined in
Section~\ref{sec:queue-preliminaries}.
We allow arbitrary atomic predicates
$p:\mathbb R^2\to\{0,1\}$, with formulas
\[
  \varphi::=\top\mid p\mid\neg\varphi\mid
    \varphi\wedge\varphi\mid\varphi\mathbf U_I\varphi
\]
where $I\subseteq\mathbb R_{\geq0}$ is an interval with real endpoints, bounded
or unbounded, open or closed at either end, including punctual intervals.
We write $\sigma_w,t\models p$ when $p(\sigma_w(t))=1$, and Boolean
connectives have their usual semantics. For $\alpha\mathbf U_I\beta$ to hold at $t$,
some witness time $u\geq t$ must satisfy $u-t\in I$ and $\sigma_w,u\models\beta$, with
$\sigma_w,v\models\alpha$ for every $v\in[t,u)$ and, under Maler and Nickovic's
convention~\cite{STL2004}, also at~$u$. Our proof works under either
convention, and since we allow unbounded intervals, it also covers their
logic, which uses bounded intervals.

We prove the separation on finite traces using the EF game of
Section~\ref{sec:tptl-ef-separation}.

Let $\mathsf{AP}_\varphi=\{p_1,\ldots,p_m\}$ be the atomic predicates of $\varphi$.
Since atoms read only the current signal value, we can replace $\sigma_w$ by the signal
$\chi_w:\mathbb R_{\geq0}\to2^{\mathsf{AP}_\varphi}$ with $\chi_w(t)=\{p_i: p_i(\sigma_w(t))=1\}$ and read $\varphi$ as an \MTL formula
over $\chi_w$. Since Maler and Nickovic's $\alpha\mathbf U_I\beta$ is equivalent
to $\alpha\mathbf U_I(\alpha\wedge\beta)$ without their requirement that $\alpha$
hold at the witness time, we drop that requirement. If $\varphi$ has rational interval endpoints, the
translations $\mathcal T$ and $\mathcal N$ of
Section~\ref{sec:tptl-ef-separation} give a \TPTL formula
$\varphi^\sharp=\mathcal N(\mathcal T(\varphi))$ with strict until, whose clock
constants are the finite endpoints of $\varphi$, such that
$\sigma_w,t\models\varphi$ if and only if $\chi_w,\nu,t\models\varphi^\sharp$ for
every queue trace $w$, time $t\geq0$ and clock valuation $\nu$. We define
$\operatorname{rk}(\varphi)$ as for \TPTL, with $\mathbf U_I$ in place of
$\mathbf U$. Then $\operatorname{rk}(\varphi^\sharp)=\operatorname{rk}(\varphi)$,
since only $\alpha$ and clock comparisons are conjoined to witness formulas, and
$\mathcal N(\alpha\mathbf U\beta)$ has the rank of $\alpha\mathbf U\beta$.

\begin{figure}[t]
\centering
\begin{tikzpicture}[x=2cm,y=0.36cm,font=\small]
  \foreach \name/\xs/\apath in {K/0/{(0,0) -- (1.06,0) -- (1.06,1) -- (1.524,1) -- (1.524,2) -- (1.548,2) -- (1.548,3) -- (1.572,3) -- (1.572,4) -- (1.596,4) -- (1.596,5) -- (2.65,5)},L/6.3/{(0,0) -- (1.03,0) -- (1.03,1) -- (1.06,1) -- (1.06,2) -- (1.09,2) -- (1.09,3) -- (1.54,3) -- (1.54,4) -- (1.58,4) -- (1.58,5) -- (2.65,5)}}{
    \begin{scope}[xshift=\xs cm]
      \fill[apxOrange!15] (1,0) rectangle (1.62,5);
      \draw[apx/axis] (0,0) -- (2.75,0) node[right,font=\scriptsize,text=black] {$t$};
      \draw[apx/axis] (0,0) -- (0,6.1);
      \foreach \x/\l in {1/\Delta,1.5/\frac32\Delta,1.75/\frac74\Delta,2.25/\frac94\Delta}
        \draw[apxGray!60] (\x,0) -- (\x,-0.2) node[below,apx/tick] {$\l$};
      \foreach \k/\l in {1/r,3/s,5/C}
        \draw[apxGray!60] (0,\k) -- (-0.06,\k) node[left,apx/tick] {$\l$};
      \draw[line width=1.3pt,apxBlue] \apath;
      \draw[line width=1.3pt,apxVerm,densely dashed] (0,0) -- (1.81,0) -- (1.81,1) -- (2.274,1) -- (2.274,2) -- (2.298,2) -- (2.298,3) -- (2.322,3) -- (2.322,4) -- (2.346,4) -- (2.346,5) -- (2.65,5);
      \node[font=\small] at (0.4,5.3) {$\sigma_{\name}$};
    \end{scope}}
  \begin{scope}[shift={(2.2,7.1)}]
    \draw[line width=1.3pt,apxBlue] (0,0) -- (0.3,0) node[right,font=\scriptsize,text=black] {$a(t)$};
    \draw[line width=1.3pt,apxVerm,densely dashed] (1,0) -- (1.3,0) node[right,font=\scriptsize,text=black] {$d(t)$};
    \fill[apxOrange!15] (2,-0.4) rectangle (2.3,0.4);
    \node[right,font=\scriptsize] at (2.3,0) {arrival counts differ};
  \end{scope}
\end{tikzpicture}
\caption{The signals $\sigma_K$ and $\sigma_L$ of $K=V^T_{r,r}$ and $L=V^T_{s,r}$ in
Lemma~\ref{lem:stl-burst-ef-pair}, drawn for $C=5$, $r=1$ and $s=3$, with
event times from Equation~\eqref{eq:stl-burst-times}. Departures coincide, and
arrival counts differ only on the shaded interval, where the matched blocks
and $\alpha(r)=\alpha(s)$ keep the two traces indistinguishable. In $K$ every latency
is below $\Delta$, but in $L$ packet $r$ waits longer than $\Delta$.}
\label{fig:app-stl}
\end{figure}
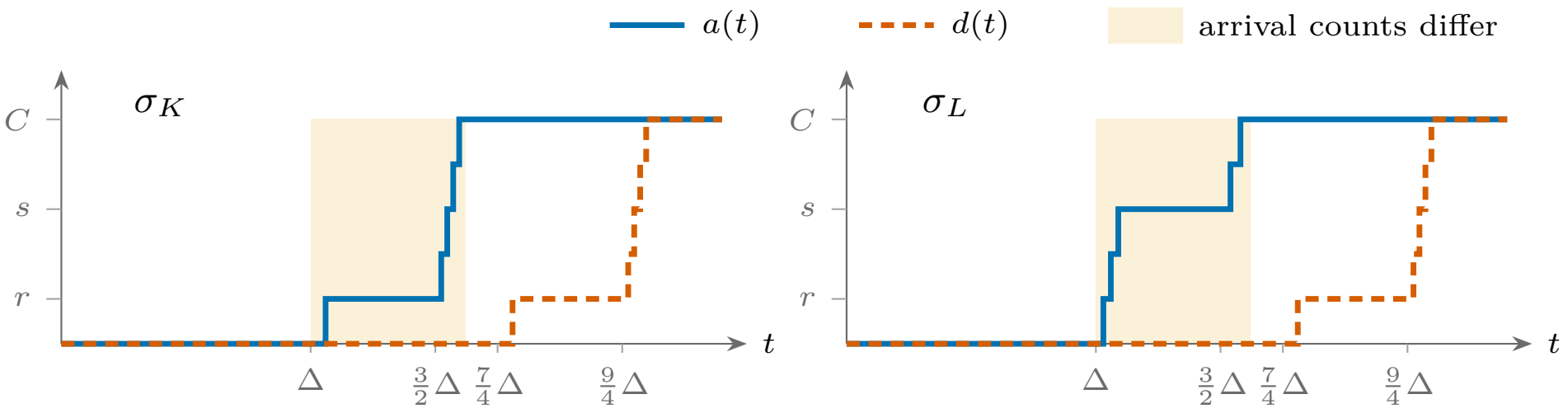

Our countermodels consist of four bursts of closely spaced arrivals or departures. Fix $\Delta>0$,
$T\in\left(0,\frac{\Delta}{16}\right]$, an integer $C\geq1$ and $e,r\in\{0,\ldots,C\}$. As in
Section~\ref{sec:tptl-ef-game}, we split time into periods $[nT,(n+1)T)$
and each period into five bands at the phases
$\frac15,\frac25,\frac35,\frac45$, giving each burst its own phases and leaving
band $0$, which contains phase $0$, empty. The targets $b_1=\Delta$,
$b_2=\frac{3\Delta}{2}$, $b_3=\frac{7\Delta}{4}$ and $b_4=\frac{9\Delta}{4}$ are spaced so that only
packets from burst $1$ to burst $4$ wait longer than $\Delta$, and burst $j$
occupies band $j$ of period $\pi_j=\left\lceil\frac{b_j}{T}\right\rceil$, with its
$i^{th}$ event at
\begin{equation}
  T\left(\pi_j+\frac{j+\frac{i}{c_j+1}}{5}\right)
  \qquad \text{where }1\leq i\leq c_j.
  \label{eq:stl-burst-times}
\end{equation}
The bursts hold $c_1=e$ and $c_2=C-e$ arrivals and $c_3=r$ and $c_4=C-r$
departures, forming the trace $V_{e,r}^{T}$ (Figure~\ref{fig:app-stl}).

\begin{lemma}[Burst traces]
\label{lem:stl-burst-traces}
$V_{e,r}^{T}$ is a valid finite queue trace with strictly increasing timestamps,
in which all arrivals precede all departures, every packet departs, and every
event occurs before $3\Delta$. It satisfies $\mathrm{maxlat}(a,d,\Delta)$ if and
only if $e\leq r$.
\end{lemma}

\begin{proof}
Burst $j$ lies in $[b_j,b_j+2T)$, and the targets are at least $\frac{\Delta}{4}\geq4T$
apart, so the bursts occur in order and every event occurs before
$\frac{9\Delta}{4}+2T<3\Delta$. Packet $i$ arrives in
burst $1$ if and only if $i<e$, and departs in burst $3$ if and only if $i<r$.
If $e\leq r$, no packet arrives in burst $1$ and departs in burst $4$, so every
latency is below $\frac{3\Delta}{4}+2T<\Delta$. If $e>r$, packet $r$ does, with latency
above $\frac{9\Delta}{4}-(\Delta+2T)>\Delta$. Thus, applying
Lemma~\ref{lem:maxlat-count-timestamps} proves the claim.
\end{proof}

Before its first departure, the signal $\sigma_w$ of a burst trace $w$ takes
values $(k,0)$, so $\chi_w$ takes the labels
$\alpha(k)=\{p_i: p_i(k,0)=1\}$. To compare arrival bursts, we model a band
containing a burst of $c\geq0$ arrivals after $\ell\geq0$ earlier ones by the labeled linear
order $B_{\ell,c}$ on $[0,1)$ with labeling function
$x\mapsto\alpha(\ell+\lfloor(c+1)x\rfloor)$, whose events lie at $x=\frac{i}{c+1}$.
Band $j\in\{1,2\}$ of period $\pi_j$ is a copy of such an order under the
rescaling $x=5\xi-j$.

\begin{lemma}[Indistinguishable burst traces]
\label{lem:stl-burst-ef-pair}
Let $\varphi$ be an \STL formula with rational interval endpoints, atomic
predicates $p_1,\ldots,p_m$ and $q=\operatorname{rk}(\varphi)$. Let $\Delta>0$, and
let $T\in\left(0,\frac{\Delta}{16}\right]$ be such that every finite interval
endpoint in $\varphi$ is a multiple of $T$. Then there are integers $C\geq1$ and
$0\leq r<s<C$, depending only on $p_1,\ldots,p_m$ and $q$, such that $G_q(P_0)$
holds in the game for $\varphi^\sharp$ between $\chi_K$ and $\chi_L$, where
$K=V_{r,r}^{T}$ and $L=V_{s,r}^{T}$.
\end{lemma}

\begin{proof}
By Lemma~\ref{lem:finite-order-game-types}, the signatures
$\operatorname{sig}_{q,0}$ of labeled linear orders with labels in
$2^{\mathsf{AP}_\varphi}$ form a finite set $S_q$. $K$ and $L$ differ only in their
arrival counts from the start of the first burst to the end of the second burst, so
Duplicator needs three things: (1) $q$-round matches between the first bursts $B_{0,r}$ and
$B_{0,s}$, (2) between the second bursts $B_{r,C-r}$ and $B_{s,C-s}$, both of which
follow from equating the signatures and (3) $\alpha(r)=\alpha(s)$ for the times
between the two bursts, where $K$ has $r$ arrivals and $L$ has $s$.
As $\alpha(i)$ is one of $2^m$ sets and both signatures lie in $S_q$, these three
values range over at most $N = 2^m|S_q|^2$ combinations as $i$ varies.
Thus, using the pigeonhole principle with $C=N+1$ gives $0\leq r<s<C$ agreeing on all three,
which depend only on the predicates and $q$.

We build a phase strategy for $q$ rounds by answering each phase $\xi$ with a
phase $\xi'$ in the same band. In bands $0$, $3$ and $4$, where $K$ and $L$ have
the same events, Duplicator answers $\xi'=\xi$. In band $j\in\{1,2\}$, it uses the
match between the $j^{th}$ arrival bursts through $x=5\xi-j$. Each match preserves
order and equality within its band, and every answer stays in the band of its
move, so the order and equality of phases are preserved.

Unlike in Lemma~\ref{lem:tptl-periodic-ef-pair}, $K$ and $L$ are not periodic, so
we show $\chi_K(t)=\chi_L(t')$ for $t=(n+\xi)T$ and $t'=(n+\xi')T$ in every period
$n$. In band $j\in\{1,2\}$ of period $\pi_j$, no packet has departed yet, so these
labels are those of the matched copies of the burst orders. Elsewhere, $\xi'=\xi$
or the band of $\xi$ has no events in period $n$, so $\sigma_K(t)=\sigma_L(t')$,
or $\sigma_K(t)=(r,0)$ and $\sigma_L(t')=(s,0)$, where $\alpha(r)=\alpha(s)$.
The clock constants of $\varphi^\sharp$ are multiples of $T$, so
Lemma~\ref{lem:tptl-phase-strategy} gives $G_q(P_0)$.
\end{proof}

\begin{theorem}[STL separation]
\label{thm:maxlat-stl-separation}
For every $\Delta>0$, no \STL formula with rational interval endpoints expresses
$\mathrm{maxlat}(a,d,\Delta)$ on valid finite queue traces with strictly
increasing timestamps in which every packet departs, even when every event
occurs before $3\Delta$.
\end{theorem}

\begin{proof}
Suppose that $\varphi$ expresses maximum latency, and let $T=\frac1M$ for a common
multiple $M$ of the denominators of its endpoints with $M\geq\frac{16}{\Delta}$.
Lemma~\ref{lem:stl-burst-ef-pair} gives $G_{\operatorname{rk}(\varphi)}(P_0)$ for $K=V_{r,r}^{T}$ and
$L=V_{s,r}^{T}$, so by Lemma~\ref{lem:tptl-ef-preservation}, $\varphi^\sharp$
and hence $\varphi$ has the same truth value at $0$ on both. Since $r<s$,
only $K$ satisfies maximum latency by Lemma~\ref{lem:stl-burst-traces}, a
contradiction.
\end{proof}

\begin{corollary}[Real endpoints]
\label{cor:maxlat-stl-real-endpoints}
Theorem~\ref{thm:maxlat-stl-separation} also holds for real interval endpoints.
\end{corollary}

\begin{proof}
Write $\varphi_{\gamma}$ for $\varphi$ with its interval endpoints replaced by a
tuple $\gamma$ of nonnegative reals. We express by a first-order formula
$S(\gamma,\Delta)$ over $(\mathbb R,<,+)$ that there are two traces as in
Theorem~\ref{thm:maxlat-stl-separation}, each with $C$ packets, on which
$\varphi_{\gamma}$ agrees at $0$ but only one satisfies
$\mathrm{maxlat}(a,d,\Delta)$. This works because $C$ does not depend on
$\gamma$, and at each time $t$ the atoms depend only on how many
arrivals and departures occur by $t$. By Theorem~\ref{thm:maxlat-stl-separation}'s proof,
$S(\gamma,\Delta)$ holds for all rational $\gamma,\Delta$. Since $(\mathbb Q,<,+)$
is an elementary substructure of $(\mathbb R,<,+)$~\cite{Marker2002}, it also holds
for all real $\gamma,\Delta$. Thus no $\varphi_{\gamma}$ expresses maximum latency.
\end{proof}

Since valid traces with strictly increasing timestamps form a subclass of all valid queue traces, the
separation also holds on all valid queue traces. It also holds for atoms $p$ that
read $h(\sigma_w(t))$ for a fixed function $h$, such as the backlog $a(t)-d(t)$,
since $p \circ h$ is again a predicate on $\sigma_w(t)$. Our proof uses intervals only through their
endpoints. If until may use any set
$I\subseteq\mathbb R_{\geq0}$ of witness delays in place of an interval, it is
possible to write $\neg(\top\mathbf U_{\mathbb Q_{\geq0}}\neg\psi)$, which states
that $\psi$ holds at every rational delay, and to encode non-computable functions
in the choice of $I$. We do not consider such extensions here.

\section{Linear Hybrid Automata}
\label{sec:strict-swa-lha-separation}

\subsection{Automata and observed timed words}

Hybrid automata combine finite control with continuously evolving
variables~\cite{HA1993,Henzinger1996}. We consider a linear hybrid
model generalizing that of Cassez and Larsen~\cite{SWA2000}, allowing fixed real
coefficients and arbitrary Boolean combinations of linear comparisons
as location invariants.

\begin{definition}[Linear hybrid automaton]
\label{def:lha-model}
A linear hybrid automaton is a tuple
\[
  \mathcal A=(\Lambda,n,\Sigma,E,c_{\mathrm{init}},F,I,R,o)
\]
where $\Lambda$ is a finite set of locations, $\Sigma$ is a finite event
alphabet, and $E$ is a finite set of discrete transitions. There are
$n\in\mathbb N_0$ continuous variables, and a valuation $\nu\in\mathbb R^n$
assigns a value to each. The initial configuration
$c_{\mathrm{init}}=(\lambda_{\mathrm{init}},\mathbf{0})$
consists of a fixed location $\lambda_{\mathrm{init}}\in\Lambda$ and
the zero valuation $\mathbf 0\in\mathbb R^n$, and
$F\subseteq\Lambda$ is the set of accepting locations.

Continuous evolution in a location $\lambda$ is constrained by its
invariant $I_\lambda$ and its permitted rate vectors $R(\lambda)$.
Each $I_\lambda$ is specified by a finite Boolean combination of affine
comparisons on the valuation. We also write $I_\lambda$ for the subset
of $\mathbb R^n$ satisfying those comparisons. The rate vectors satisfy
\[
 R(\lambda)=\prod_{x=1}^{n}[\ell_{\lambda,x},u_{\lambda,x}]
\]
where $\ell_{\lambda,x},u_{\lambda,x}\in\mathbb R$ and
$\ell_{\lambda,x}\leq u_{\lambda,x}$ for $x \in \{1, \ldots, n\}$.
Thus every coordinate has a nonempty bounded interval of rates.

Discrete changes are specified by the transitions in $E$. Each transition
is a tuple ${\gamma=(\lambda,g,\alpha,\mu,\lambda')}$,
where $\lambda,\lambda'\in\Lambda$ are the source and target locations,
$g$ is a finite Boolean combination of affine comparisons, and $\alpha\in\Sigma\cup\{\tau\}$ is its label, where
$\tau\notin\Sigma$ marks a silent transition. The affine assignment is
$\mu(\nu)=M_\gamma\nu+b_\gamma$ with $M_\gamma\in\mathbb R^{n\times n}$ and
$b_\gamma\in\mathbb R^n$.

We define a map $o:\Lambda\to\{0,1\}$ specifying which locations have
observable delays.
Time spent in $\lambda$ counts toward the observed timestamps if and only if
$o(\lambda)=1$.
\end{definition}

Our definition and semantics generalize those of Cassez and Larsen~\cite{SWA2000}.
Configurations are pairs $(\lambda,\nu)$ with $\lambda\in\Lambda$ and
$\nu\in\mathbb R^n$. In a continuous transition
${(\lambda,\nu)\xrightarrow{\delta}(\lambda,\nu+\delta\rho)}$, time
$\delta\geq0$ passes at a constant rate $\rho\in R(\lambda)$, and the
invariant must hold throughout, that is, $\nu+u\rho\in I_\lambda$ for
$0\leq u\leq\delta$. In a discrete transition
${(\lambda,\nu)\xrightarrow{\gamma}(\lambda',\mu(\nu))}$ with $\gamma\in E$,
the guard $g(\nu)$ and the target invariant $I_{\lambda'}(\mu(\nu))$ must
hold. Runs are finite sequences of such transitions, in any order, starting
at $c_{\mathrm{init}}$.

Observed time $t^{\mathrm{obs}}$ starts at zero and accumulates
$o(\lambda)\delta$ on each continuous transition. Discrete transitions leave
$t^{\mathrm{obs}}$ unchanged. The \emph{observed timed word} of a run is the
sequence formed by recording $(t^{\mathrm{obs}},\alpha)$ at every discrete
transition with $\alpha\in\Sigma$, in run order while omitting $\tau$
transitions. Finite runs ending in $F$ are accepting, and $L(\mathcal A)$ is
the set of their observed timed words.

We write $\SWA_{\tau}$ for the subclass of \LHA in which each variable has
derivative either $0$ or $1$ in every location, guards and invariants are
Boolean combinations of comparisons $x\bowtie c$ and $x-y\bowtie c$, and assignments set some
variables to nonnegative constants while leaving the others unchanged. These
are the stopwatch automata of~\cite{SWA2000}, and we add the subscript $\tau$
to stress that silent transitions and unobservable delays are allowed.

\subsection{Parameterized arrivals and departures}

For a positive integer $m$, we construct a family of queue traces
parameterized by the points $p=(p_1,\ldots,p_m)$ in the open cube
$P=(-1,1)^m$.
We number arrivals and departures separately from $0$ in chronological order.
Consider a bijection
\[
  \eta:\{0,\ldots,2m-1\}
  \longrightarrow \{1,\ldots,m\}\times\{-,+\}
\]
and if $\eta(r)=(i,\varepsilon)$, define the time of the $r^{th}$ arrival by
\begin{equation}
  s_p(r)=2r+1+
  \begin{cases}
    -p_i/4,&\varepsilon=-\\
     p_i/4,&\varepsilon=+
  \end{cases}
  \qquad p\in P,\quad 0\leq r<2m
  \label{eq:swa-paired-arrivals}
\end{equation}
where the two arrivals that $\eta$ assigns to coordinate $i$ move in opposite
directions as $p_i$ varies. Hence, if $p_i\neq q_i$, one of them occurs
strictly earlier under $p$ than under $q$.
Set $B=4m+2$ and place one additional arrival at time $B$.
For $0\leq r\leq 2m$, define
\[
  a_p(r)=
  \begin{cases}
    s_p(r),&0\leq r<2m\\
    B,&r=2m
  \end{cases}
\]
listing the $2m+1$ arrival times. The last arrival occurs at time $B$ for every $p\in P$, providing a
common boundary at which runs on different arrival prefixes can be compared.
Next, set $\theta=B+1$ and define
\begin{equation}
  d_p(r)=a_p(r)+\theta,
  \qquad 0\leq r\leq 2m
  \label{eq:swa-deadline-suffix}
\end{equation}
listing the times of $2m+1$ occurrences of $D$.
For $p,q\in P$, define the timed word
\[
  w_{p,q}=
  (a_p(0),A)\cdots(a_p(2m),A)\;
  (d_q(0),D)\cdots(d_q(2m),D)
\]
and let $\mathcal W_m=\{w_{p,q}\mid p,q\in P\}$.

\begin{lemma}[Latency of the parameterized words]
\label{lem:lha-parameterized-latency}
For every $p,q\in P$, the word $w_{p,q}$ is a valid queue trace with
$4m+2$ events, strictly increasing timestamps, and no unmatched arrivals.
Moreover, $w_{p,q}\models\mathrm{maxlat}(a,d,\theta)$ if and only if $p=q$.
\end{lemma}

\begin{proof}
Each displacement in Equation~\eqref{eq:swa-paired-arrivals} has
absolute value less than $1/4$. Since $2r+1$ increases by $2$ between
consecutive indices, $s_p(r+1)-s_p(r)>3/2$.
Also, $s_p(0)>3/4$ and
\[
  s_p(r)<4m-\frac34<B
  \qquad0\leq r<2m.
\]
Hence arrival times are positive and strictly increasing, as are departure
times obtained by adding $\theta$ to the arrival times for $q$. The first
departure time is $a_q(0)+\theta>B$, so all arrivals precede all departures.
Consequently, departures never outnumber arrivals at any time.
There are $2m+1$ events of each label, and every arrival has its
corresponding departure.

If $p=q$, Equation~\eqref{eq:swa-deadline-suffix} gives
$d_p(r)-a_p(r)=\theta$ for every $r$, so the bound holds by
Lemma~\ref{lem:maxlat-count-timestamps}.
Suppose that $p\neq q$, and choose $i$ with $p_i\neq q_i$. Let $r$ satisfy
$\eta(r)=(i,+)$ if $p_i<q_i$ and $\eta(r)=(i,-)$ otherwise.
Equation~\eqref{eq:swa-paired-arrivals} then gives $a_p(r)<a_q(r)$, so
$d_q(r)-a_p(r)=a_q(r)-a_p(r)+\theta>\theta$, and $w_{p,q}$ violates the
bound by Lemma~\ref{lem:maxlat-count-timestamps}.
\end{proof}

\subsection{The boundary-configuration argument}

An \LHA $\mathcal A$ expressing $\mathrm{maxlat}(a,d,\theta)$ on $\mathcal W_m$
must accept every $w_{p,p}$ and reject every $w_{p,q}$ when $p\neq q$,
by Lemma~\ref{lem:lha-parameterized-latency}. To compare the accepting
runs on $w_{p,p}$, we examine their configurations at a boundary
immediately after either the last arrival or a silent transition between
the last arrival and the first departure. Each such split decomposes a run $\sigma$ as
$\sigma=\sigma^-\sigma^+$, with $\sigma^-$ the run prefix ending at the
boundary and $\sigma^+$ the remaining run. We record the boundary
configuration as $c=(\lambda,\nu,t^{\mathrm{obs}})$, where $\lambda$ is the current location, $\nu\in\mathbb R^n$ is the
valuation, and $t^{\mathrm{obs}}$ is the observed time. We include the
observed time because each departure timestamp in $\sigma^+$ equals
$t^{\mathrm{obs}}$ plus the delay accumulated before that departure.

Since $\mathcal A$ is nondeterministic, an observed timed word may have several accepting runs, and a run may yield
several boundary configurations. For $p\in P$, let $U_p$ be the set of all
boundary configurations of accepting runs of $\mathcal A$ on $w_{p,p}$.

\begin{lemma}[Separation of boundary configurations]
\label{lem:lha-boundary-separation}
If $\mathcal A$ expresses $\mathrm{maxlat}(a,d,\theta)$ on
$\mathcal W_m$, then the sets $U_p$ for $p\in P$ are nonempty and
pairwise disjoint.
\end{lemma}

\begin{proof}
By Lemma~\ref{lem:lha-parameterized-latency}, $\mathcal A$ accepts every
$w_{p,p}$, so $U_p\neq\varnothing$ for every $p\in P$.
Now suppose that $c\in U_p\cap U_q$ with $p\neq q$.
Choose accepting runs $\sigma_p^-\sigma_p^+$ on $w_{p,p}$ and
$\sigma_q^-\sigma_q^+$ on $w_{q,q}$ whose boundary configurations
are both $c$. Since $\sigma_p^-$ ends at $c$ and $\sigma_q^+$ starts
at $c$, the concatenation $\sigma_p^-\sigma_q^+$ is an accepting run
with arrivals at $a_p(r)$ and departures at $d_q(r)$, and hence has
observed timed word $w_{p,q}$.
By Lemma~\ref{lem:lha-parameterized-latency}, this word violates
maximum latency, contradicting the hypothesis on $\mathcal A$.
\end{proof}

We now take $\mathcal A=\mathcal A_\top$, an \LHA with $n$ continuous variables
whose location invariants hold for every valuation. Given a boundary configuration $c\in U_p$, choose an accepting run
$\sigma$ on $w_{p,p}$ with configuration $c$ at the boundary. Let $\Gamma^-$
and $\Gamma^+$ be the finite sequences of discrete transitions in the two
subruns $\sigma^-$ and $\sigma^+$, call $\Gamma=(\Gamma^-,\Gamma^+)$ the
transition pair, and let $N=|\Gamma^-|+|\Gamma^+|$. We represent $\sigma$ by
$N$ consecutive steps, where step $j$ consists of a continuous segment of
duration $e_j\geq0$ followed by discrete transition $j$, for $0\leq j<N$.
Let $\nu_j$ and $\nu'_j$ be the valuations at the start and end of segment
$j$, respectively. The change in continuous variable $x$ during that
segment is $z_{j,x}=\nu'_j(x)-\nu_j(x)$.
With the parameter $p$, these quantities form the tuple
\[
  \omega=
  \bigl(p,\,(e_j)_{0\leq j<N},\,
  (z_{j,x})_{0\leq j<N,\,1\leq x\leq n}\bigr).
\]
For each transition pair $\Gamma$, let $\Omega_\Gamma$ be the set of
tuples $\omega$ representing accepting runs on $w_{p,p}$, for some
$p\in P$, with transition pair $\Gamma$. Write $\nu(\omega)$ and
$t^{\mathrm{obs}}(\omega)$ for the boundary valuation and observed time
of the run represented by $\omega$.

\begin{lemma}[Affine representation of accepting runs]
\label{lem:lha-affine-run-representation}
Every accepting run of $\mathcal{A}_\top$ on $w_{p,p}$ admits a tuple
representation $\omega$ preserving the observed timed word and boundary
configuration. For each $\Gamma$, a finite Boolean combination of affine
comparisons characterizes membership in $\Omega_\Gamma$.
The boundary location depends only on $\Gamma$, while $\nu(\omega)$
and $t^{\mathrm{obs}}(\omega)$ are affine in $\omega$.
\end{lemma}

\begin{proof}
Since the invariants of $\mathcal A_\top$ hold everywhere, consecutive
continuous transitions of $\sigma^-$ or $\sigma^+$ in a location $\lambda$,
with durations $\delta_i$ and rates $\rho_i$, can be replaced by one
transition of duration $\delta=\sum_i\delta_i$. If $\delta>0$, the rate
$\sum_i\delta_i\rho_i/\delta$ lies in the convex set $R(\lambda)$ and
reaches the same valuation and observed time. If $\delta=0$, the valuation
is unchanged. Inserting zero-duration segments between consecutive discrete
transitions and removing trailing continuous transitions then gives
$\omega$ with the same observed timed word and accepting
location.

For a transition pair $\Gamma$, the sequence $\Gamma^-\Gamma^+$ must form
a path from the initial location $\lambda_{\mathrm{init}}$ to an accepting
location, with $2m+1$ observed $A$-transitions in $\Gamma^-$, $2m+1$
observed $D$-transitions in $\Gamma^+$, and all other transitions silent.
Otherwise, $\Omega_\Gamma=\varnothing$. When $\Gamma$ forms such a path,
we write the sequence as $\gamma_0,\ldots,\gamma_{N-1}$, where
\[
  \gamma_j=(\lambda_j,g_j,\alpha_j,\mu_j,\lambda_{j+1}),
  \qquad 0\leq j<N.
\]
Segment $j$ precedes $\gamma_j$ in location $\lambda_j$, so we write
$\ell_{j,x}=\ell_{\lambda_j,x}$ and $u_{j,x}=u_{\lambda_j,x}$ for its rate
bounds. For $0\leq j<N$ and $1\leq x\leq n$, we then have
\begin{equation}
  e_j\geq0
  \quad\wedge\quad
  \ell_{j,x}e_j\leq z_{j,x}\leq u_{j,x}e_j
  \label{eq:lha-affine-rate-constraints}
\end{equation}
and the valuations satisfy
\[
\begin{aligned}
  \nu_0=\mathbf{0}\quad\wedge\quad
  \nu'_j(x)=\nu_j(x)+z_{j,x}\quad\wedge\quad
  \nu_{j+1}=\mu_j(\nu'_j).
\end{aligned}
\]
Since each $\mu_j$ is affine, both $\nu_j$ and $\nu'_j$ are affine
in $\omega$, so the guards $g_j(\nu'_j)$ are Boolean combinations
of affine comparisons. Each segment $j'$ adds $o(\lambda_{j'})e_{j'}$
to the observed time. Thus the observed time at transition $\gamma_j$ is
\[
  t_j^{\mathrm{obs}}(\omega)=\sum_{j'=0}^{j}o(\lambda_{j'})e_{j'}.
\]
If $\gamma_j$ is the $r^{th}$ $A$-transition, then $t_j^{\mathrm{obs}}(\omega)=a_p(r)$,
and if it is the $r^{th}$ $D$-transition, then $t_j^{\mathrm{obs}}(\omega)=d_p(r)$.
Since $a_p(r)$ and $d_p(r)$ are affine in $p$, the rate constraints,
guards, and event-time equations, together with $p\in P$, form a finite
Boolean combination of affine comparisons in $\omega$.

Conversely, suppose that $\omega$ satisfies the affine constraints for $\Gamma$.
For $e_j>0$, the rate vector $\rho_j$ with coordinates $z_{j,x}/e_j$ belongs
to $R(\lambda_j)$ by the rate constraints~\eqref{eq:lha-affine-rate-constraints},
and a continuous transition of duration $e_j$ at rate $\rho_j$ changes each
variable $x$ by $e_j\rho_{j,x}=z_{j,x}$, while for $e_j=0$
all $z_{j,x}$ vanish and we may choose any rate vector in $R(\lambda_j)$.
Together with the path conditions on $\Gamma$, the valuation equations,
guards, and event-time equations give an accepting run on $w_{p,p}$ represented by $\omega$, proving
that the constraints characterize membership in $\Omega_\Gamma$.

Finally, the boundary valuation $\nu(\omega)$ and observed time
$t^{\mathrm{obs}}(\omega)$ are affine in $\omega$, since
\[
  \nu(\omega)=\nu_{|\Gamma^-|}
  \qquad
  t^{\mathrm{obs}}(\omega)=t_{|\Gamma^-|-1}^{\mathrm{obs}}(\omega)
\]
while the boundary location $\lambda_{|\Gamma^-|}$ depends only on $\Gamma$.
\end{proof}

To partition $\Omega_\Gamma$, we first normalize the affine comparisons
characterizing it by moving all terms to the left-hand side. Let $f_1,\ldots,f_k$ be the resulting affine expressions.
For $s\in\{-1,0,1\}^k$, we define a sign class by
\[
  Q_{\Gamma,s}=
  \{\omega\in\Omega_\Gamma\mid
    \operatorname{sgn}(f_i(\omega))=s_i
    \text{ for }1\leq i\leq k\}
\]
where $\operatorname{sgn}:\mathbb R\to\{-1,0,1\}$ is the signum function.
Given a nonempty sign class $Q$, define its affine subspace $H_Q$ by
\[
  H_Q=\{\omega\mid f_i(\omega)=0\text{ for all }i\text{ with }s_i=0\}
\]
and let $V_Q$ be its parallel vector space. 

\begin{lemma}[Finite partition by signs]
\label{lem:lha-sign-partition}
The nonempty sets $Q_{\Gamma,s}$ form a finite partition of
$\Omega_\Gamma$. For each such $Q$ and every $\omega\in Q$ and
$v\in V_Q$, there exists $\varepsilon>0$ such that $\omega+\kappa v\in Q$
for every $\kappa\in\mathbb R$ with $|\kappa|<\varepsilon$.
\end{lemma}

\begin{proof}
Every $\omega \in \Omega_\Gamma$ has a unique sign vector, so the nonempty
sets $Q_{\Gamma, s}$ form a partition with at most $3^k$ members.
Let $\omega\in Q$ and $v\in V_Q$, where $Q=Q_{\Gamma,s}$. Since $V_Q$ is
parallel to $H_Q$, $f_i(\omega+\kappa v)=0$ for every
$\kappa\in\mathbb R$ when $s_i=0$. When $s_i\neq0$, $f_i(\omega)\neq0$,
so continuity ensures that $f_i(\omega+\kappa v)$ keeps the sign of
$f_i(\omega)$ for sufficiently small $|\kappa|$. Since there are finitely
many $f_i$, a common $\varepsilon>0$ can be chosen to preserve all signs.
For $|\kappa|<\varepsilon$, every affine comparison has the same truth
value at $\omega$ and $\omega+\kappa v$. Hence the constraints
defining $\Omega_\Gamma$ remain satisfied, and
$\omega+\kappa v\in Q$.
\end{proof}

\begin{lemma}[Dimension bound from boundary equality]
\label{lem:lha-affine-dimension-bound}
Let $Q$ be a nonempty sign class. Suppose that affine maps
$F_Q:H_Q\to\mathbb R^m$ and $C_Q:H_Q\to\mathbb R^{n+1}$,
with respective linear parts $F_Q^L$ and $C_Q^L$ on $V_Q$, satisfy
$F_Q(\omega)=F_Q(\omega')$ for all $\omega,\omega'\in Q$ with
$C_Q(\omega)=C_Q(\omega')$.
Then $\ker C_Q^L\subseteq\ker F_Q^L$, and $F_Q(Q)$ lies in an affine
subspace of dimension at most $n+1$.
\end{lemma}

\begin{proof}
Choose $v\in\ker C_Q^L$ and $\omega\in Q$.
Lemma~\ref{lem:lha-sign-partition} gives a nonzero
$\kappa\in\mathbb R$ for which $\omega+\kappa v\in Q$. Since
$C_Q^L(v)=0$, we have $C_Q(\omega+\kappa v)=C_Q(\omega)$,
and thus by assumption, $F_Q(\omega+\kappa v)=F_Q(\omega)$,
which gives $\kappa F_Q^L(v)=0$ since $F_Q$ is affine.
As $\kappa\neq0$, we obtain $F_Q^L(v)=0$, proving the kernel inclusion.
By rank--nullity,
$\operatorname{rank}F_Q^L\leq\operatorname{rank}C_Q^L\leq n+1$.
Choose $\omega_0\in Q$. For every $\omega\in Q$, the difference $\omega-\omega_0$ belongs to $V_Q$, so
\[
  F_Q(\omega)=F_Q(\omega_0)+F_Q^L(\omega-\omega_0).
\]
Thus $F_Q(Q)$ lies in the affine subspace
$F_Q(\omega_0)+\operatorname{im}F_Q^L$, whose dimension is at most $n+1$.
\end{proof}

\begin{lemma}[Separation for invariant-free \LHA]
\label{lem:swa-lha-preliminary-bound}
Let $\mathcal A_\top$ be an \LHA with $n$ continuous variables whose location
invariants hold for every valuation, and let $m=n+2$. Then $\mathcal A_\top$
does not express $\mathrm{maxlat}(a,d,\theta)$ on $\mathcal W_m$.
\end{lemma}

\begin{proof}
Suppose, for contradiction, that $\mathcal{A}_\top$ expresses maximum latency
on $\mathcal W_m$. We consider the sets $U_p$ for all $p\in P$,
which are nonempty and pairwise disjoint by Lemma~\ref{lem:lha-boundary-separation}.

For each transition pair $\Gamma$ and nonempty sign class
$Q\subseteq\Omega_\Gamma$, let $F_Q$ be the parameter projection, mapping $\omega$
to its first component $p$, and $C_Q$ the boundary map. Both are affine on $H_Q$ by
Lemma~\ref{lem:lha-affine-run-representation}:
\[
\begin{aligned}
  F_Q &: H_Q\longrightarrow\mathbb R^m
  &F_Q(\omega)&=p\\
  C_Q &: H_Q\longrightarrow\mathbb R^{n+1}
  &C_Q(\omega)&=
  \bigl(\nu(\omega),t^{\mathrm{obs}}(\omega)\bigr)
\end{aligned}
\]
Let $\omega,\omega'\in Q$ with $C_Q(\omega)=C_Q(\omega')$. The runs they
represent also share the boundary location, which depends only on $\Gamma$,
so their common boundary configuration lies in
$U_{F_Q(\omega)}\cap U_{F_Q(\omega')}$. Lemma~\ref{lem:lha-boundary-separation}
then gives $F_Q(\omega)=F_Q(\omega')$, so $F_Q(Q)$ is contained in an
affine subspace of dimension at most $n+1<m=n+2$ by Lemma~\ref{lem:lha-affine-dimension-bound}.

Since $\mathcal{A}_\top$ has finitely many discrete transitions, there are
only countably many transition pairs $\Gamma$, and each $\Omega_\Gamma$ has
finitely many sign classes $Q$ by Lemma~\ref{lem:lha-sign-partition}.
For every $p\in P$, an accepting run on $w_{p,p}$ is represented
by $\omega\in\Omega_\Gamma$ for some $\Gamma$, with $\omega\in Q$
for one of its sign classes. Since $F_Q(\omega)=p$, the sets $F_Q(Q)$
cover $P$, and each lies in an affine subspace of dimension at most $n+1<m$,
a closed set with empty interior. Thus countably many such sets would cover
the open cube $P$, contrary to the Baire category theorem.
\end{proof}

\subsection{Location invariants and latency bounds}

\begin{lemma}[Elimination of location invariants]
\label{lem:lha-invariant-elimination}
For every \LHA $\mathcal A$ with $n$ continuous variables, there is an \LHA
$\mathcal{A}_\top$ with $n_\top=2n+1$ continuous variables, whose location invariants
hold for every valuation, such that $L(\mathcal{A}_\top)=L(\mathcal A)$.
\end{lemma}

\begin{proof}
For each location $\lambda$ in $\mathcal A$, we express its invariant in disjunctive normal form
\[
  I_\lambda(\nu)=\bigvee_{j=1}^{k_\lambda}C_{\lambda,j}(\nu)
\]
where $k_\lambda$ is the number of disjuncts and every $C_{\lambda,j}$
is a conjunction of affine equalities and strict or non-strict inequalities.
Consider the open segment between two valuations $\nu_1$ and $\nu_2$,
consisting of the points $(1-u)\nu_1+u\nu_2$ with $u\in(0,1)$.
Let $E_{\lambda,j}(\nu_1,\nu_2)$ hold if and only if $C_{\lambda,j}$ holds
throughout this segment. Since every affine expression $f$ satisfies
$f((1-u)\nu_1+u\nu_2)=(1-u)f(\nu_1)+uf(\nu_2)$,
each comparison $f=0$ or $f\leq0$ holds on the open segment
if and only if it holds at both endpoints, while $f<0$ holds on it if and only if
\[
\begin{aligned}
  &f(\nu_1)\leq0\ \wedge\ f(\nu_2)\leq0\wedge\bigl(f(\nu_1)<0\ \vee\ f(\nu_2)<0\bigr).
\end{aligned}
\]
Reversing the inequalities handles $f\geq0$ and $f>0$, so $E_{\lambda,j}$ is
expressible as an \LHA guard.

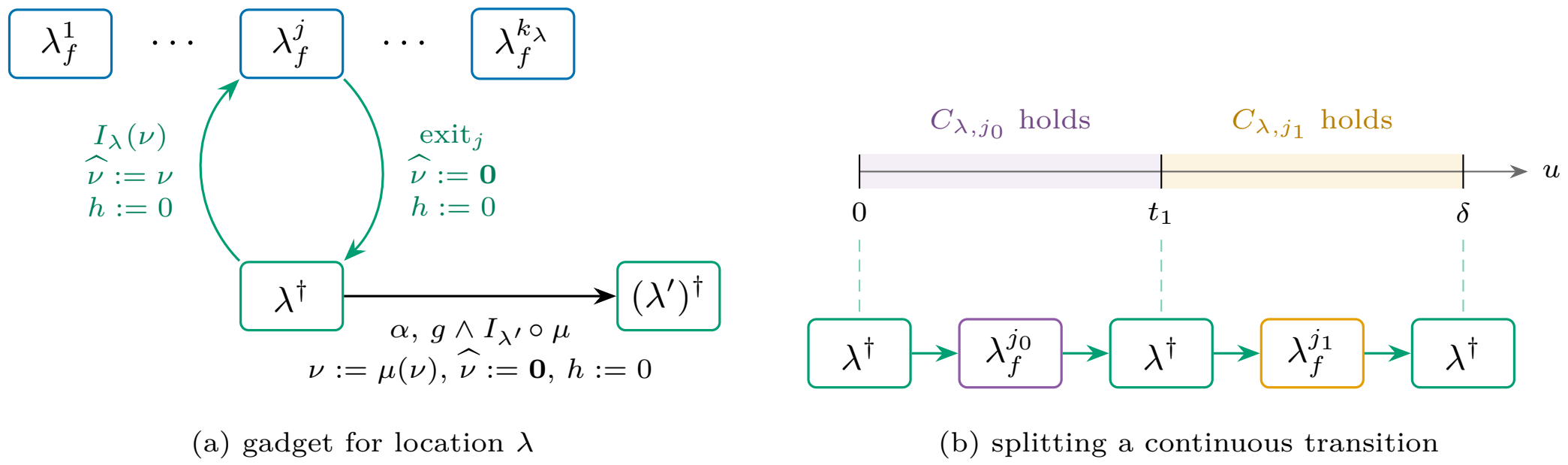
\begin{figure}[t]
\centering
\begin{minipage}[b]{0.46\textwidth}\centering
\begin{tikzpicture}
  \node[apx/base] (b) {$\lambda^\dagger$};
  \node[apx/flow,above=16mm of b] (fj) {$\lambda_f^j$};
  \node[left=2mm of fj] (dl) {$\cdots$};
  \node[apx/flow,left=2mm of dl] (f1) {$\lambda_f^1$};
  \node[right=2mm of fj] (dr) {$\cdots$};
  \node[apx/flow,right=2mm of dr] (fk) {$\lambda_f^{k_\lambda}$};
  \node[apx/base,right=24mm of b] (b2) {$(\lambda')^\dagger$};
  \draw[apx/silent] (b.north west) to[bend left=45]
    node[apx/lab,left,xshift=-2mm,text=apxGreen!80!black] {$I_\lambda(\nu)$\\$\widehat\nu:=\nu$\\$h:=0$} (fj.south west);
  \draw[apx/silent] (fj.south east) to[bend left=45]
    node[apx/lab,right,xshift=2mm,text=apxGreen!80!black] {$\mathrm{exit}_j$\\$\widehat\nu:=\mathbf{0}$\\$h:=0$} (b.north east);
  \draw[apx/arr] (b) -- node[apx/lab,below=1.5mm] {$\alpha$, $g\wedge I_{\lambda'}\!\circ\mu$\\$\nu:=\mu(\nu)$, $\widehat\nu:=\mathbf{0}$, $h:=0$} (b2);
\end{tikzpicture}\\[1mm]
{\scriptsize (a) gadget for location $\lambda$}
\end{minipage}\hfill
\begin{minipage}[b]{0.5\textwidth}\centering
\begin{tikzpicture}[x=0.95mm,y=1mm]
  \fill[apxPurple!10] (0,-1.5) rectangle (28,1.5);
  \fill[apxOrange!12] (28,-1.5) rectangle (56,1.5);
  \draw[apx/axis] (0,0) -- (62,0) node[right,font=\scriptsize,text=black] {$u$};
  \foreach \x/\l in {0/{0},28/{t_1},56/{\delta}}
    \draw (\x,1.5) -- (\x,-1.5) node[below,font=\scriptsize] {$\l$};
  \node[font=\scriptsize,text=apxPurple!80!black] at (14,4.2) {$C_{\lambda,j_0}$ holds};
  \node[font=\scriptsize,text=apxOrange!80!black] at (42,4.2) {$C_{\lambda,j_1}$ holds};
  \begin{scope}[yshift=-16mm]
    \foreach \x/\n in {0/d0,28/d1,56/d2}
      \node[apx/base] (\n) at (\x,0) {$\lambda^\dagger$};
    \node[apx/flow,draw=apxPurple] (v0) at (14,0) {$\lambda_f^{j_0}$};
    \node[apx/flow,draw=apxOrange] (v1) at (42,0) {$\lambda_f^{j_1}$};
    \foreach \a/\b in {d0/v0,v0/d1,d1/v1,v1/d2}
      \draw[apx/silent] (\a) -- (\b);
  \end{scope}
  \foreach \x in {0,28,56} \draw[apxGreen!50,densely dashed] (\x,-6) -- (\x,-12.5);
\end{tikzpicture}\\[1mm]
{\scriptsize (b) splitting a continuous transition}
\end{minipage}
\caption{Invariant elimination in Lemma~\ref{lem:lha-invariant-elimination}.
(a)~The base location $\lambda^\dagger$, flow locations $\lambda_f^j$ and a
copied transition. Green edges are silent, and $\mathrm{exit}_j$ is the exit
guard. (b)~Each subinterval between roots, on which
one disjunct of $I_\lambda$ holds, becomes one visit to the matching flow
location.}
\label{fig:app-invariant-elimination}
\end{figure}

For each location $\lambda$ in $\mathcal A$, we give $\mathcal A_\top$ a base
location $\lambda^\dagger$ where copied discrete transitions are taken, and
flow locations $\lambda_f^j$ for continuous evolution in $\lambda$, with
$j$ identifying the disjunct $C_{\lambda,j}$ used in the exit guard
(Figure~\ref{fig:app-invariant-elimination}).
We keep $n$ variables with valuation $\nu$ and add $n$ variables with valuation
$\widehat\nu\in\mathbb R^n$ to store a copy of $\nu$ on entry to a flow location,
together with a clock $h$ measuring the duration of the visit ($n_\top=2n+1$ continuous variables).
In $\lambda^\dagger$, all rates are zero and $o(\lambda^\dagger)=0$.
In $\lambda_f^j$, $\nu$ has rates in $R(\lambda)$, $\widehat\nu$ has rate zero,
$h$ has rate one, and $o(\lambda_f^j)=o(\lambda)$.
The initial location is $\lambda_{\mathrm{init}}^\dagger$ with
$\nu=\widehat\nu=\mathbf{0}$ and $h=0$. A base location $\lambda^\dagger$ is accepting
if and only if $\lambda\in F$, and no flow location is accepting.

For each $j$, a silent transition from $\lambda^\dagger$ to $\lambda_f^j$ checks
$I_\lambda(\nu)$, assigns $\widehat\nu:=\nu$ and $h:=0$, and leaves $\nu$ unchanged.
A silent transition from $\lambda_f^j$ back to $\lambda^\dagger$ leaves $\nu$
unchanged, resets $\widehat\nu:=\mathbf{0}$ and $h:=0$, and has the guard
$\mathrm{exit}_j=I_\lambda(\widehat\nu)\wedge I_\lambda(\nu)\wedge
\bigl(h=0\vee E_{\lambda,j}(\widehat\nu,\nu)\bigr)$.
These are the only discrete transitions entering or leaving $\lambda_f^j$.
Each discrete transition $(\lambda,g,\alpha,\mu,\lambda')$ of $\mathcal{A}$
becomes a transition from $\lambda^\dagger$ to $(\lambda')^\dagger$ with
the same label $\alpha$, guard $g(\nu)\ \wedge\ I_{\lambda'}(\mu(\nu))$,
and assignment $\nu:=\mu(\nu)$, $\widehat\nu:=\mathbf{0}$, $h:=0$.
Thus, every new guard is a finite Boolean combination of affine comparisons,
and every assignment is affine.

We first consider a continuous transition
$(\lambda,\nu)\xrightarrow{\delta}(\lambda,\nu+\delta\rho)$ of
$\mathcal A$, with $\delta>0$. For each comparison $f\bowtie0$ of $I_\lambda$,
the map $u\mapsto f(\nu+u\rho)$ is affine, so it is either constant or
has exactly one root. Splitting the interval $[0,\delta]$ at all such roots
in $(0,\delta)$ gives subintervals with endpoints $0=t_0<\cdots<t_K=\delta$.
For $0\leq i<K$, invariant comparisons have constant truth values on
$(t_i,t_{i+1})$, so some $C_{\lambda,j_i}(\nu+u\rho)$ holds for
$u\in(t_i,t_{i+1})$, and $\nu+t_i\rho$ and $\nu+t_{i+1}\rho$ lie in $I_\lambda$, since the
invariant holds throughout the transition.
$\mathcal A_\top$ therefore simulates each subinterval by entering
$\lambda_f^{j_i}$, evolving $\nu$ at rate $\rho$ for $t_{i+1}-t_i$ time
units, and returning to $\lambda^\dagger$. Since
$\sum_{i=0}^{K-1}o(\lambda)(t_{i+1}-t_i)=o(\lambda)\delta$,
observed time is unchanged. For $\delta=0$, entry and exit with $h=0$
suffice. Every accepting run of $\mathcal A$ is therefore simulated
by an accepting run of $\mathcal A_\top$ with the same observed timed word.
Hence $L(\mathcal A)\subseteq L(\mathcal A_\top)$.

Conversely, let $\sigma$ be an accepting run of $\mathcal A_\top$.
During a visit to $\lambda_f^j$, let $e_i$ be the continuous-segment
durations and $\rho_i\in R(\lambda)$ the rates of $\nu$, with
$\delta=\sum_i e_i$. For $\delta>0$, by convexity of $R(\lambda)$,
$\rho=\delta^{-1}\sum_i e_i\rho_i\in R(\lambda)$, and $\nu=\widehat\nu+\delta\rho$.
At exit, $h=\delta>0$, so the guard gives
$I_\lambda(\widehat\nu)\wedge I_\lambda(\nu)\wedge E_{\lambda,j}(\widehat\nu,\nu)$.
Hence $(\lambda,\widehat\nu)\xrightarrow{\delta}(\lambda,\nu)$ is a continuous
transition of $\mathcal A$. For $\delta=0$, $\nu=\widehat\nu\in I_\lambda$, so
$(\lambda,\widehat\nu)\xrightarrow{0}(\lambda,\widehat\nu)$ is a transition of $\mathcal A$.
Delays at $\lambda^\dagger$ change neither variables nor observed time,
so we discard them. Replacing each visit and copied discrete transition
by the corresponding transition of $\mathcal A$ gives an accepting run
with the same observed timed word, even when the run is empty and
$\lambda_{\mathrm{init}}\in F$. Hence $L(\mathcal A_\top)=L(\mathcal A)$.
\end{proof}

\begin{lemma}[Scaling observed time]
\label{lem:lha-time-scaling}
For $\beta>0$, let $\mathcal A_\beta$ denote an \LHA constructed from $\mathcal A$
by dividing every rate bound by $\beta$, leaving all other components unchanged. Then
\[
  L(\mathcal A_\beta)=\{\beta w\mid w\in L(\mathcal A)\}
\]
where $\beta w$ multiplies every timestamp of $w$ by $\beta$.
For every valid queue trace $w$ and $\Delta>0$,
\[
  w\models\mathrm{maxlat}(a,d,\Delta)
  \quad\Longleftrightarrow\quad
  \beta w\models\mathrm{maxlat}(a,d,\beta\Delta).
\]
\end{lemma}

\begin{proof}
We match each continuous transition of $\mathcal A$ with duration $e$ and
rate $\rho$ to a transition of $\mathcal A_\beta$ with duration
$\beta e$ and rate $\rho/\beta$. Both transitions follow the same valuations,
since at elapsed time $u$ in the original transition, the scaled
transition reaches that valuation at time $\beta u$.
Thus the invariant holds throughout one transition if and only if it
holds throughout the other, and the observed duration changes from
$o(\lambda)e$ to $\beta o(\lambda)e$.

We apply $(e,\rho)\mapsto(\beta e,\rho/\beta)$ to every continuous transition.
This map is a bijection, with inverse $(e,\rho)\mapsto(e/\beta,\beta\rho)$,
and leaves discrete transitions and acceptance unchanged. Hence $L(\mathcal A_\beta)=\{\beta w\mid w\in L(\mathcal A)\}$.
Positive scaling preserves event order and the correspondence between
arrivals and departures, and multiplies every latency $d_i-a_i$ by $\beta$,
so the latency conditions are equivalent by Lemma~\ref{lem:maxlat-count-timestamps}.
\end{proof}

\begin{theorem}[\LHA separation]
\label{thm:maxlat-strict-swa-lha-separation}
For every $\Delta>0$, no \LHA, and hence no non-deterministic $\SWA_\tau$,
expresses $\mathrm{maxlat}(a,d,\Delta)$ over finite timed words with
strictly increasing timestamps.
\end{theorem}

\begin{proof}
Suppose that an \LHA $\mathcal A$ expresses maximum latency for some fixed $\Delta>0$.
Lemma~\ref{lem:lha-invariant-elimination} gives an invariant-free automaton
$\mathcal{A}_\top$ with the same observed language and $n_\top=2n+1$ variables,
where $n$ is the number of variables of $\mathcal A$.

For $m=n_\top+2=2n+3$, consider $\mathcal W_m$ and its latency bound
$\theta$ used in Lemma~\ref{lem:swa-lha-preliminary-bound}.
We set $\beta=\theta/\Delta>0$.
By Lemma~\ref{lem:lha-time-scaling}, dividing the rate bounds of
$\mathcal{A}_\top$ by $\beta$ gives an invariant-free \LHA expressing
maximum latency with bound $\theta$, contradicting
Lemma~\ref{lem:swa-lha-preliminary-bound} on $\mathcal W_m$.

Finally, $\SWA_\tau$ is a subclass of \LHA with the same observation and
silent-transition semantics, so the same separation holds.
\end{proof}

\begin{corollary}[Cassez--Larsen \LHA]
\label{cor:lha-cassez-larsen}
No Cassez--Larsen \LHA expresses $\mathrm{maxlat}(a,d,\Delta)$ for any
$\Delta>0$ over finite timed words with strictly increasing timestamps.
\end{corollary}

\begin{proof}
Let $\mathcal H$ be a Cassez--Larsen \LHA, which has a corresponding
\SWA $\mathcal S$ with unobservable delays accepting the same language under
their semantics~\cite{SWA2000}.
Each variable of $\mathcal S$ has one rate per location, so consecutive
delays of $\mathcal S$ under our semantics merge into one delay under
their semantics. Also, their runs begin with a delay, so the zero valuation
must satisfy the invariant of the initial location of $\mathcal S$. We can
enforce this with a fresh initial location and a silent edge into the original
one, and the resulting automaton accepts the language of $\mathcal H$ under
our semantics. Theorem~\ref{thm:maxlat-strict-swa-lha-separation} then applies.
\end{proof}

Timed automata, and stopwatch automata without silent transitions, are
subclasses of $\SWA_\tau$, so by
Theorem~\ref{thm:maxlat-strict-swa-lha-separation}, neither can express
maximum latency.

\section{Conclusion}
\label{sec:conclusion}

For every positive latency bound, we proved that maximum latency is
inexpressible in future \TPTL and \MTL under continuous-time semantics, in
nondeterministic \LHA and hence in \TA and the Cassez--Larsen stopwatch model,
and in \STL over cumulative-count signals. The \TPTL and \STL proofs
share a common failure mode, since formulas of
bounded rank cannot distinguish large arrival counts within a period or a burst.
For \LHA, finitely many real variables cannot store arbitrarily many
arrival times.

In principle, one could try using hybrid-system tools such as KeYmaera X~\cite{KeYmaeraX2015},
HyTech~\cite{HyTech1997} and PHAVer+PPLite~\cite{PHAVer2005,PPLite2020} to model
queues and reason about their performance. However, it is not yet clear whether
hybrid automata are the right formalism for specifying complex network behaviors
and proving performance properties. Performance properties may also have structure
that a new logic could exploit, leading to clearer specifications or specialized
verification algorithms. We leave these questions to future work.

\section*{Use of Generative AI}

The proofs in this paper were formalized in Lean 4 with the assistance of
OpenAI's GPT-5.4 and are available at
\url{https://github.com/ankpradh/maxlat-inexpressibility}.

\bibliography{references}

\appendix

\section{Illustrations}
\label{app:illustrations}

\setcounter{totalnumber}{6}
\setcounter{topnumber}{4}
\renewcommand{\topfraction}{0.95}
\renewcommand{\bottomfraction}{0.95}
\renewcommand{\textfraction}{0.05}
\renewcommand{\floatpagefraction}{0.85}
\setlength{\floatsep}{10pt plus 2pt minus 2pt}
\setlength{\textfloatsep}{12pt plus 2pt minus 2pt}

In this appendix, we illustrate the dependencies of
Section~\ref{sec:tptl-ef-separation} and the constructions of
Section~\ref{sec:strict-swa-lha-separation}, and each figure refers to the
definitions and lemmas it depicts. Throughout, we draw arrivals as blue
circles and departures as vermilion squares.

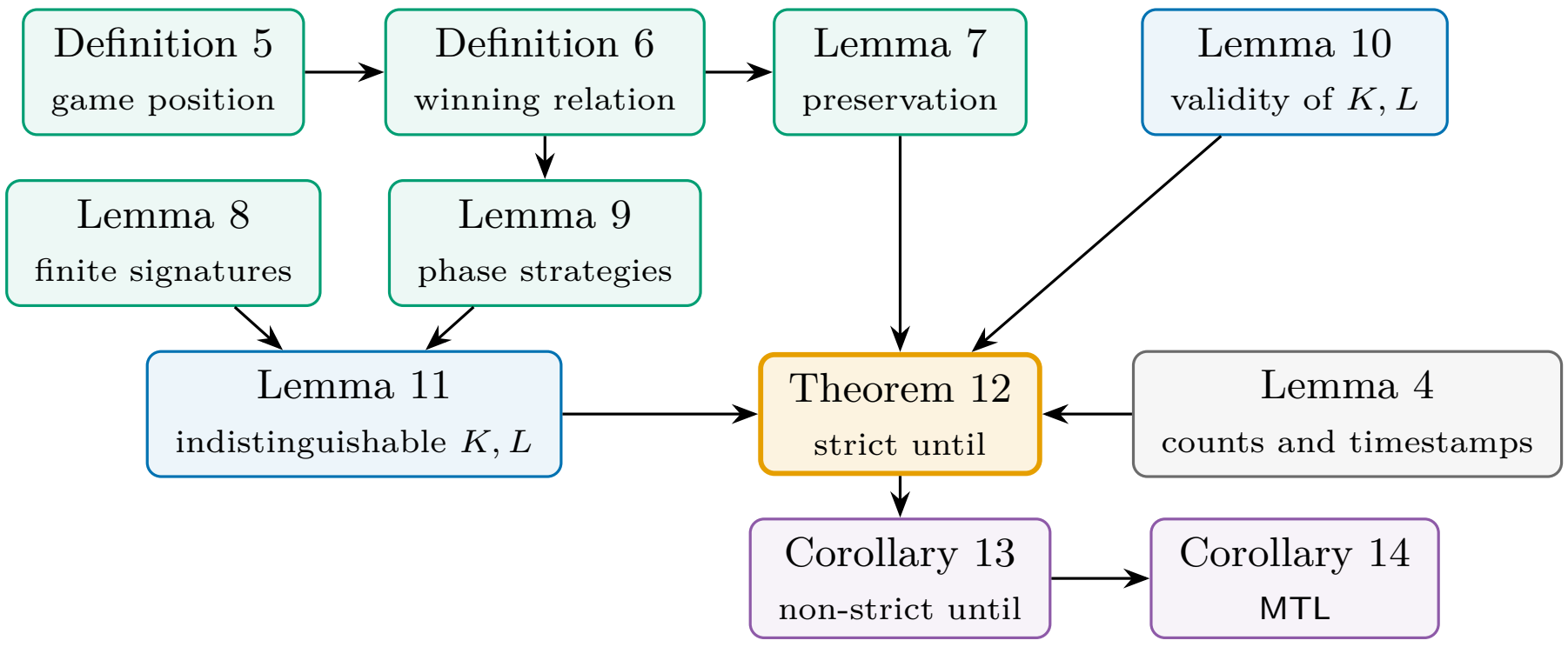
\begin{figure}[htbp]
\centering
\begin{tikzpicture}[font=\small,
    game/.style={apx/box,draw=apxGreen,fill=apxGreen!7},
    cons/.style={apx/box,draw=apxBlue,fill=apxBlue!7},
    ext/.style={apx/box,draw=apxPurple,fill=apxPurple!7},
    prior/.style={apx/box,draw=apxGray,fill=apxGray!6},
    main/.style={apx/box,draw=apxOrange,fill=apxOrange!12,line width=1.1pt}]
  \node[game]  (d1)  at (0,0)      {Definition~\ref{def:tptl-game-position}\\{\scriptsize game position}};
  \node[game]  (d2)  at (2.9,0)    {Definition~\ref{def:tptl-winning-relation}\\{\scriptsize winning relation}};
  \node[game]  (l3)  at (5.6,0)    {Lemma~\ref{lem:tptl-ef-preservation}\\{\scriptsize preservation}};
  \node[cons]  (l5)  at (8.6,0)    {Lemma~\ref{lem:tptl-periodic-validity}\\{\scriptsize validity of $K,L$}};
  \node[game]  (l4)  at (0,-1.3)   {Lemma~\ref{lem:finite-order-game-types}\\{\scriptsize finite signatures}};
  \node[game]  (lph) at (2.9,-1.3) {Lemma~\ref{lem:tptl-phase-strategy}\\{\scriptsize phase strategies}};
  \node[cons]  (l6)  at (1.45,-2.6) {Lemma~\ref{lem:tptl-periodic-ef-pair}\\{\scriptsize indistinguishable $K,L$}};
  \node[main]  (thm) at (5.6,-2.6)  {Theorem~\ref{thm:maxlat-tptl-ef-separation}\\{\scriptsize strict until}};
  \node[prior] (l23) at (9.0,-2.6)  {Lemma~\ref{lem:maxlat-count-timestamps}\\{\scriptsize counts and timestamps}};
  \node[ext]   (cns) at (5.6,-3.85) {Corollary~\ref{cor:maxlat-tptl-nonstrict-separation}\\{\scriptsize non-strict until}};
  \node[ext]   (mtl) at (8.6,-3.85) {Corollary~\ref{cor:maxlat-mtl-separation}\\{\scriptsize \MTL}};
  \draw[apx/arr] (d1) -- (d2);
  \draw[apx/arr] (d2) -- (l3);
  \draw[apx/arr] (d2) -- (lph);
  \draw[apx/arr] (l4) -- (l6);
  \draw[apx/arr] (lph) -- (l6);
  \draw[apx/arr] (l3) -- (thm);
  \draw[apx/arr] (l6) -- (thm);
  \draw[apx/arr] (l5) -- (thm);
  \draw[apx/arr] (l23) -- (thm);
  \draw[apx/arr] (thm) -- (cns);
  \draw[apx/arr] (cns) -- (mtl);
\end{tikzpicture}
\caption{Dependencies among the \TPTL results of
Section~\ref{sec:tptl-ef-separation}. Green boxes set up the EF game, blue
boxes build the countermodels $K$ and $L$, and purple boxes extend the
\TPTL separation to non-strict until and \MTL. Orange box is the main
theorem, and grey box is a result from Section~\ref{sec:queue-preliminaries}.
We omit arrows implied by transitivity.}
\label{fig:app-tptl-roadmap}
\end{figure}

\begin{figure}[htbp]
\centering
\begin{tikzpicture}[x=0.95cm,y=0.8cm,font=\small]
  \foreach \row/\y/\lab in {A/0/{arrivals, $t$},D/-1.7/{departures, $t-\theta$}}{
    \draw[apx/axis] (0,\y) -- (11,\y);
    \node[left,font=\scriptsize,align=right] at (-0.1,\y) {\lab};
    \foreach \x in {0,...,10} \draw[apxGray!50] (\x,\y) -- (\x,\y-0.1);
  }
  \foreach \x/\l in {0/0,1/1,3/3,5/5,7/7,10/B}
    \node[below,apx/tick] at (\x,-0.12) {$\l$};
  \foreach \c/\sgn/\col/\lab in {1/1/apxPurple/{+p_1},3/-1/apxOrange/{-p_2},5/-1/apxPurple/{-p_1},7/1/apxOrange/{+p_2}}{
    \fill[\col!18] (\c-0.25,-0.14) rectangle (\c+0.25,0.14);
    \fill[\col!18] (\c-0.25,-1.84) rectangle (\c+0.25,-1.56);
    \node[apx/evA] at (\c+0.12*\sgn,0) {};
    \node[apx/evD] at (\c+0.12*\sgn,-1.7) {};
    \draw[-{Stealth[length=1.6mm]},line width=0.9pt,\col] (\c-0.22*\sgn,0.42) -- (\c+0.22*\sgn,0.42);
    \node[font=\scriptsize,above,text=\col!80!black] at (\c,0.48) {${\lab}/4$};
    \draw[apxGray!60,densely dashed] (\c+0.12*\sgn,-0.48) -- (\c+0.12*\sgn,-1.5);
  }
  \node[apx/evA] at (10,0) {};
  \node[apx/evD] at (10,-1.7) {};
  \draw[apxGray!60,densely dashed] (10,-0.48) -- (10,-1.5);
  \node[font=\scriptsize,text=apxGray] at (11.2,-0.85) {shift by $\theta$};
\end{tikzpicture}
\caption{The arrival and departure times of $w_{p,p}$ from
Section~\ref{sec:strict-swa-lha-separation}, drawn for $m=2$, $B=10$ and the
bijection $\eta$ with $\eta(0)=(1,+)$, $\eta(1)=(2,-)$, $\eta(2)=(1,-)$ and
$\eta(3)=(2,+)$. By Equation~\eqref{eq:swa-paired-arrivals}, the $r^{th}$ arrival lies
in the shaded window of width $\frac12$ around $2r+1$, and the two arrivals
assigned to $p_i$ (same color) move in opposite directions as $p_i$
increases (arrows). By Equation~\eqref{eq:swa-deadline-suffix}, departures repeat the
arrivals shifted by $\theta=B+1$. In $w_{p,q}$, the departures follow $q$
instead, which violates the bound $\theta$ whenever $p\neq q$
(Lemma~\ref{lem:lha-parameterized-latency}).}
\label{fig:app-parameterized}
\end{figure}
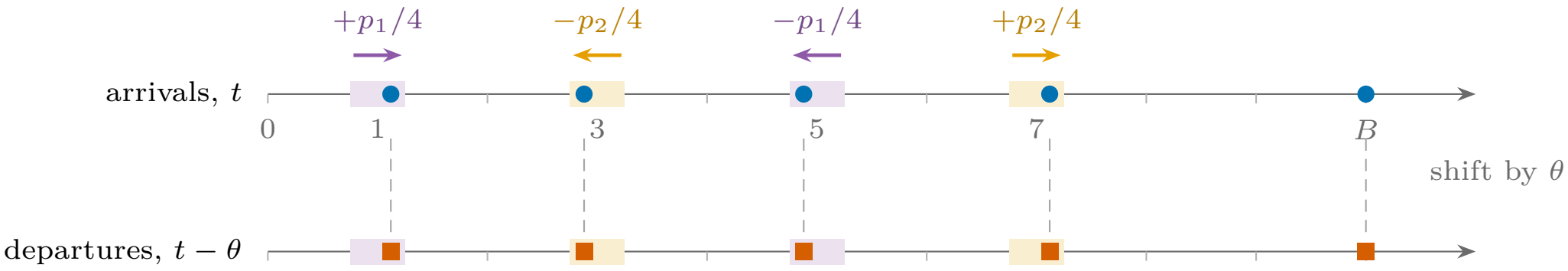

\begin{figure}[htbp]
\centering
\begin{tikzpicture}[font=\small]
  \node[apx/state,font=\scriptsize] (ip) at (-5,1.1) {$c_{\mathrm{init}}$};
  \node[apx/state,font=\scriptsize] (iq) at (-5,-1.1) {$c_{\mathrm{init}}$};
  \node[apx/state,draw=apxOrange,line width=1pt] (c) at (0,0) {$c$};
  \node[apx/accept] (fp) at (5,1.1) {};
  \node[apx/accept] (fq) at (5,-1.1) {};
  \begin{scope}[on background layer]
    \draw[line width=7pt,apxOrange!35] (ip) -- (c);
    \draw[line width=7pt,apxOrange!35] (c) -- (fq);
  \end{scope}
  \draw[apx/arr] (ip) -- node[apx/lab,above=2pt,sloped] {$\sigma_p^-$ reads arrivals $a_p$} (c);
  \draw[apx/arr] (iq) -- node[apx/lab,below=2pt,sloped] {$\sigma_q^-$ reads arrivals $a_q$} (c);
  \draw[apx/arr] (c) -- node[apx/lab,above=2pt,sloped] {$\sigma_p^+$ reads departures $d_p$} (fp);
  \draw[apx/arr] (c) -- node[apx/lab,below=2pt,sloped] {$\sigma_q^+$ reads departures $d_q$} (fq);
  \node[apx/lab,right=2pt of fp] {accepts $w_{p,p}$};
  \node[apx/lab,right=2pt of fq,text=apxOrange!80!black,align=left] {$\sigma_p^-\sigma_q^+$\\accepts $w_{p,q}$};
  \node[apx/lab,left=2pt of ip] {on $w_{p,p}$};
  \node[apx/lab,left=2pt of iq] {on $w_{q,q}$};
  \node[apx/lab,text=apxOrange!80!black] at (0,-1.45) {shared boundary configuration $c$};
\end{tikzpicture}
\caption{The splicing argument of Lemma~\ref{lem:lha-boundary-separation}.
If accepting runs on $w_{p,p}$ and $w_{q,q}$ reach the same boundary
configuration $c$, then the prefix of the first followed by the suffix of the
second (highlighted) is an accepting run on $w_{p,q}$, which violates maximum
latency when $p\neq q$ by Lemma~\ref{lem:lha-parameterized-latency}. Hence
$U_p\cap U_q=\varnothing$. Double circles are accepting.}
\label{fig:app-splice}
\end{figure}
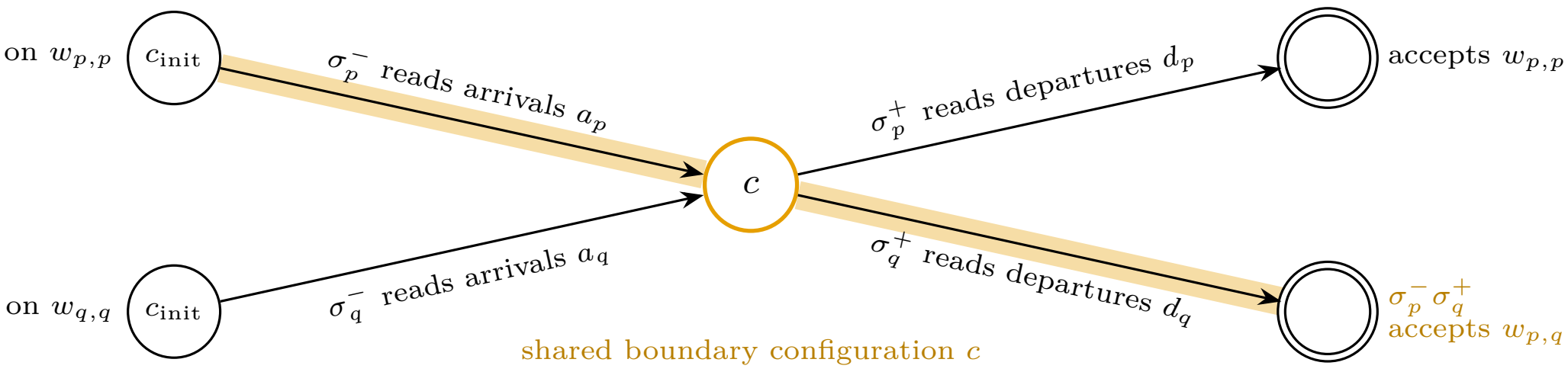

\begin{figure}[htbp]
\centering
\begin{tikzpicture}[x={(1.3cm,0cm)},y={(0.65cm,0.46cm)},z={(0cm,1.3cm)},font=\small,
    plane/.style={fill=#1,fill opacity=0.10,draw=#1,draw opacity=0.55,line width=0.5pt},
    patch/.style={fill=#1,fill opacity=0.40,draw=#1!80!black,line width=0.7pt}]
  \draw[apxBlue!60,densely dashed] (-1,1,-1) -- (-1,-1,-1);
  \draw[apxBlue!60,densely dashed] (-1,1,-1) -- (1,1,-1);
  \draw[apxBlue!60,densely dashed] (-1,1,-1) -- (-1,1,1);
  \draw[plane=apxOrange] (-1,-0.8,-1) -- (1,-0.8,-1) -- (1,1,0.8) -- (-1,1,0.8) -- cycle;
  \draw[patch=apxOrange] (-0.45,-0.305,-0.505) -- (0.6,-0.44,-0.64) -- (0.35,0.415,0.215) -- (-0.55,0.595,0.395) -- cycle;
  \draw[plane=apxGreen] (-0.4,-1,-1) -- (-0.4,1,-1) -- (-0.4,1,1) -- (-0.4,-1,1) -- cycle;
  \draw[patch=apxGreen] (-0.4,-0.45,-0.45) -- (-0.4,0.6,-0.6) -- (-0.4,0.35,0.35) -- (-0.4,-0.55,0.55) -- cycle;
  \draw[plane=apxPurple] (-0.5,1,-1) -- (1,-0.5,-1) -- (1,-0.5,1) -- (-0.5,1,1) -- cycle;
  \draw[patch=apxPurple] (-0.088,0.588,-0.45) -- (0.7,-0.2,-0.6) -- (0.512,-0.012,0.35) -- (-0.163,0.663,0.55) -- cycle;
  \draw[plane=apxVerm] (-1,-1,0.3) -- (1,-1,0.3) -- (1,1,0.3) -- (-1,1,0.3) -- cycle;
  \draw[patch=apxVerm] (-0.45,-0.45,0.3) -- (0.6,-0.6,0.3) -- (0.35,0.35,0.3) -- (-0.55,0.55,0.3) -- cycle;
  
  \draw[apxBlue,line width=0.7pt] (-1,-1,-1) -- (1,-1,-1) -- (1,1,-1) -- (1,1,1) -- (-1,1,1) -- (-1,-1,1) -- cycle;
  \draw[apxBlue,line width=0.7pt] (-1,-1,1) -- (1,-1,1) -- (1,1,1);
  \draw[apxBlue,line width=0.7pt] (1,-1,-1) -- (1,-1,1);
  \node[text=apxBlue,anchor=south west] at (-1,1,1) {$P=(-1,1)^m$};
  \node[draw=black,fill=white,circle,inner sep=1.4pt,line width=0.8pt] (pt) at (0.65,0.7,-0.65) {};
  \node[font=\scriptsize,anchor=west,fill=white,fill opacity=0.8,text opacity=1,inner sep=1pt] at (pt.east) {uncovered $p$};
  \draw[apxGray,fill=apxGray,fill opacity=0.10,draw opacity=0.55]
    (canvas cs:x=2.5cm,y=0.85cm) rectangle (canvas cs:x=2.9cm,y=1.1cm);
  \node[font=\scriptsize,anchor=west,align=left] at (canvas cs:x=2.95cm,y=0.97cm)
    {affine subspace of\\dimension $\leq n+1<m$};
  \draw[apxGray!80!black,fill=apxGray,fill opacity=0.40]
    (canvas cs:x=2.5cm,y=0.2cm) rectangle (canvas cs:x=2.9cm,y=0.45cm);
  \node[font=\scriptsize,anchor=west] at (canvas cs:x=2.95cm,y=0.32cm) {image $F_Q(Q)$};
\end{tikzpicture}
\caption{The covering argument in the proof of
Lemma~\ref{lem:swa-lha-preliminary-bound}, drawn for $m=3$. By
Lemma~\ref{lem:lha-affine-dimension-bound}, each of the countably many
images $F_Q(Q)$ (dark patches) lies in an affine subspace of dimension at most
$n+1<m$, here a plane through the cube (light patches), which is a closed set with empty
interior. By the Baire category theorem, countably many such sets cannot cover
the open cube $P$, so some $p\in P$ lies in no $F_Q(Q)$, contradicting that
every $w_{p,p}$ has an accepting run.}
\label{fig:app-baire}
\end{figure}
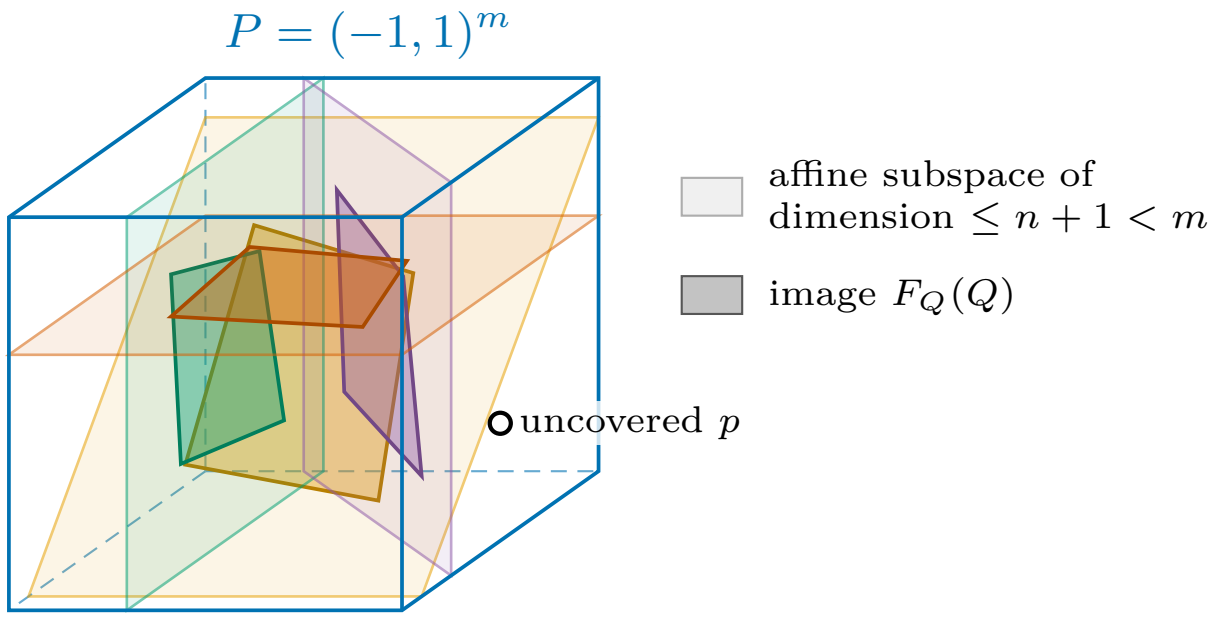

\begin{figure}[htbp]
\centering
\begin{tikzpicture}[node distance=5mm and 6mm,font=\small,
    cons/.style={apx/box,draw=apxBlue,fill=apxBlue!7},
    geom/.style={apx/box,draw=apxGreen,fill=apxGreen!7},
    red/.style={apx/box,draw=apxPurple,fill=apxPurple!7},
    prior/.style={apx/box,draw=apxGray,fill=apxGray!6},
    main/.style={apx/box,draw=apxOrange,fill=apxOrange!12,line width=1.1pt}]
  \node[cons] (l62) {Lemma~\ref{lem:lha-parameterized-latency}\\{\scriptsize latency of $w_{p,q}$}};
  \node[cons,below=of l62] (l63) {Lemma~\ref{lem:lha-boundary-separation}\\{\scriptsize disjoint $U_p$}};
  \node[geom,right=9mm of l62] (l64) {Lemma~\ref{lem:lha-affine-run-representation}\\{\scriptsize affine runs}};
  \node[geom,right=of l64] (l65) {Lemma~\ref{lem:lha-sign-partition}\\{\scriptsize sign classes}};
  \node[geom,right=of l65] (l66) {Lemma~\ref{lem:lha-affine-dimension-bound}\\{\scriptsize dimension bound}};
  \node[main,below=of l65] (l67) {Lemma~\ref{lem:swa-lha-preliminary-bound}\\{\scriptsize invariant-free LHA}};
  \node[main,below=6mm of l67] (t610) {Theorem~\ref{thm:maxlat-strict-swa-lha-separation}\\{\scriptsize LHA and $\SWA_\tau$}};
  \node[red,left=14mm of t610] (l68) {Lemma~\ref{lem:lha-invariant-elimination}\\{\scriptsize invariant elimination}};
  \node[red,below=3mm of l68,xshift=4mm] (l69) {Lemma~\ref{lem:lha-time-scaling}\\{\scriptsize time scaling}};
  \node[prior,left=4mm of l69] (l4) {Lemma~\ref{lem:maxlat-count-timestamps}\\{\scriptsize counts and timestamps}};
  \node[apx/box,draw=apxGray,right=7mm of t610] (cor) {Corollary~\ref{cor:lha-cassez-larsen}\\{\scriptsize Cassez--Larsen LHA}};
  \node[apx/box,draw=apxGray,below=3mm of cor] (tasw) {{\scriptsize Timed and}\\{\scriptsize Stopwatch Automata}};
  \draw[apx/arr] (l62) -- (l63);
  \draw[apx/arr] (l64) -- (l65);
  \draw[apx/arr] (l65) -- (l66);
  \draw[apx/arr] (l63) -- (l67);
  \draw[apx/arr] (l64) -- (l67);
  \draw[apx/arr] (l65) -- (l67);
  \draw[apx/arr] (l66) -- (l67);
  \draw[apx/arr] (l67) -- (t610);
  \draw[apx/arr] (l68) -- (t610);
  \draw[apx/arr] (l69) -- (t610);
  \draw[apx/arr] (t610) -- (cor);
  \draw[apx/arr] (t610) -- (tasw);
  \draw[apx/arr] (l4) -- (l69);
  \draw[apx/arr] ([xshift=-4mm]l62.west |- l4.north) |- (l62.west);
\end{tikzpicture}
\caption{Dependencies among the results of
Section~\ref{sec:strict-swa-lha-separation}. Blue boxes build and separate
the parameterized words, green boxes bound how many parameters a finite
description of runs can separate, and purple boxes reduce every \LHA and
latency bound to the invariant-free setting. Orange boxes are the main
results, and grey boxes are a result of Section~\ref{sec:queue-preliminaries}
and consequences of Theorem~\ref{thm:maxlat-strict-swa-lha-separation}.}
\label{fig:app-lha-roadmap}
\end{figure}
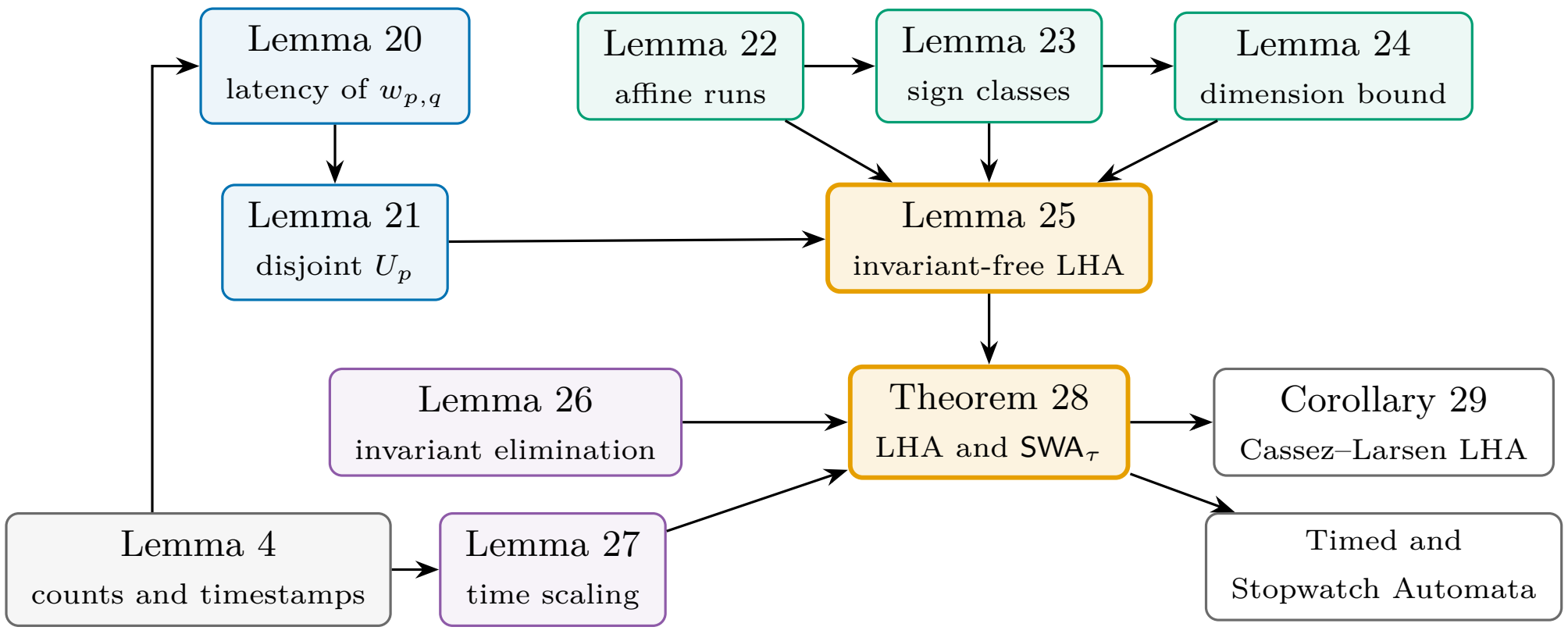

\end{document}